\documentclass[
reprint,
amsmath,amssymb,
aps,
prd,
longbibliography,
]{revtex4-2}

\usepackage{mathtools}
\usepackage{comment}
\usepackage{booktabs}
\usepackage{multirow}
\usepackage{float}
\usepackage{graphicx}
\usepackage{placeins}
\usepackage{dcolumn}
\usepackage{bm}

\begin{document}

\title{A Correction to Gravitational Radiation from Cosmic String Cusps: \\ Mover Geometries and the Coincident-Ribbon Regime}
\author{Peter A. Martin}
\affiliation{Department of Physics \& Astronomy, Vanderbilt University}
\author{Robert J. Scherrer}
\affiliation{Department of Physics \& Astronomy, Vanderbilt University}
\date{\today}

\begin{abstract}
We calculate the power spectra, $P_n$, for a simple class of cosmic string loops containing cusps that was first investigated by Vachaspati and Vilenkin. The right-moving and left-moving tangent curves for these trajectories
form great circles at an angle $\phi$ relative to each other. We find that the canonical cusp scaling, $P_n\propto n^{-4/3}$, holds for most values of $\phi$ but breaks down near the singular endpoint limits $\phi\to0,\pi$, where the spectra instead exhibit $P_n\propto n^{-1}$ behavior. The transition between these regimes is governed by the relative orientation of the two mover tangent curves on the Kibble–Turok sphere and the harmonic dependent angular widths of their radiation patterns. We derive asymptotic expressions for the harmonic power and characterize the crossover between the generic and endpoint scaling regimes. Using these results, we reevaluate the total gravitational wave emission efficiency, $\gamma$, and clarify the origin and interpretation of divergences reported in earlier calculations. Our results show that the endpoint behavior cannot be obtained by simply extrapolating the generic cusp asymptotics, thus demonstrating the importance of the underlying radiation geometry in determining the high harmonic spectrum.
\end{abstract}
\maketitle

%
%
%
%
%
%
%

\section{\label{sec:level1}Introduction}

Cosmic strings are objects theorized to have been created during an early universe spontaneous symmetry breaking phase transition \cite{Turok1984, Kibble1982, Hindmarsh1995, Vilenkin1994} through what is known as the Kibble mechanism \cite{Kibble1976c}. Below the theoretical phase transition temperature, cosmic strings formed as topological defects where the field strength of an Abelian Higgs field goes to zero \cite{Vilenkin1982}. The primordial strings formed as large cosmic horizon-scale strings. These strings intercommute with themselves and other loops and form smaller loops which decay from energy loss due to gravitational radiation \cite{Kibble1982}. This gravitational radiation is theoretically detectable by gravitational wave detectors and should contribute to the stochastic gravitational wave background (SGWB) \cite{Auclair2023}. Combined with data on loop populations \cite{Blanco-Pillado2014a, Auclair2019, Lorenz2010a}, it should be possible to determine the effects that different types and geometries of cosmic strings have on the SGWB.

A critical feature of cosmic string trajectories is the existence of cusps, which occur when a segment of the loop approaches the speed of light, $c=1$, and kinks, corresponding to a discontinuity in the string
orientation produced by string fragmentation.  Canonically, loops with cusps radiate as $P_n \propto n^{-4/3}$, while
cuspless loops with kink-on-kink collisions radiate as $P_n\propto n^{-2}$ \cite{Damour2001}. At large $n$, power output from loops with cusps dominates, and should thus contribute the most to the SGWB.

The recent work of Storm and Scherrer \cite{Storm2024} found a logarithmic correction to the power spectrum for a class
of cuspless cosmic string loops first examined by Garfinkle and Vachaspati \cite{Garfinkle1987}. Storm and Scherrer found that $P_n \propto \ln(n)n^{-2}$ instead of the predicted $P_n \propto n^{-2}$.  This existence of this log correction 
suggests a reexamination of loop trajectories with cusps, to see if the predicted $P_n \propto n^{-4/3}$
holds true.  To that end, we examine $P_n$ for a class of loops
discussed by Vachaspati and Vilenkin \cite{Vachaspati1985} and also by Burden \cite{Burden1985}.

In the next section, we review the nature of cosmic string
dynamics and provide the trajectories of interest.
In Sec. \ref{sec:gravrad} we present the basic
inputs for the calculation of gravitational radiation
for these trajectories.
Our numerical results for $P_n$ are given in Sec.
\ref{sec:numerics} where we find that $P_n$ does
not always exhibit $n^{-4/3}$ scaling, but instead can scale as $n^{-1}$ for some of our trajectories.
We introduce an analytic framework which explains this behavior by relating $P_n$ to the angular-width and level of coincidence of the left and right moving tangent
curves in Section~\ref{sec:coincidentband}.

In Section~\ref{sec:scaling}, we derive a universal scaling law that connects these two regimes and collapses the harmonic spectra for different loop geometries onto a common scaling curve. We also calculate the gravitational radiation efficiency $\gamma$ in the $n^{-1}$ regime and discuss its implications for the total gravitational wave emission from cosmic string loops.  Our results
are summarized in Sec. VII.
\section{Cosmic String Dynamics}
\label{sec:dynamics}

Varying the Nambu--Goto action \cite{Nambu1970,Goto1971}
in the conformal temporal gauge, $\gamma_{ab}=\eta_{ab}$
and $x^0=t$, yields the following equation of motion
and gauge constraints,
\begin{subequations}\label{eq:eom123}
\begin{align}
    \ddot{\mathbf{x}} - \mathbf{x}'' &= 0, \label{eq:eom} \\
    \dot{\mathbf{x}} \cdot \mathbf{x}' &= 0, \label{eq:v1} \\
    \dot{\mathbf{x}}^2 + \mathbf{x}'^2 &= 1, \label{eq:v2}
\end{align}
\end{subequations}
where the position of a point on the string, $\mathbf{x}$,
is a function of the coordinate time, $t$, and the position
along the loop, $\sigma$.
Dots and primes denote derivatives with respect to
$t$ and $\sigma$, respectively.

The solution to \eqref{eq:eom} is the sum of two curves,
\begin{equation}\label{eq:parameterization}
\mathbf{x}(\sigma,t) = \frac{L}{4\pi}
\left[\mathbf{X}_-(\sigma_-)+\mathbf{X}_+(\sigma_+)\right].
\end{equation}
The functions \(\mathbf X_-\) and \(\mathbf X_+\) describe the left- and right-moving modes of the string, which we refer to as movers. The midpoint between them determines a cosmic string loop's trajectory; and $\sigma_{\pm}$ are the left and right hand worldsheet coordinates,
\begin{equation}\label{eq:sigmapm}
\sigma_\pm \equiv \frac{2\pi}{L}(\sigma \pm t).
\end{equation}

This parametrizes the position along a loop as $\sigma$, which ranges from $0$ to $L = {M}/{\mu}$ along a loop with length, $L$, and string tension, $\mu$, the energy per unit length of the string in units where $c=1$. For a Nambu--Goto string, the total energy of the loop is $M=\mu L$, where $L$ is the invariant length of the loop, so the string tension sets the energy scale of the system. For our calculations, we normalize the movers so that $\mathbf{X}_\pm$ are dimensionless functions of the dimensionless worldsheet parameters, $\sigma_\pm$, with the loop scale set by the prefactor $L/4\pi$. Primes on $\mathbf{X}_\pm$ therefore always denote $d/d\sigma_\pm$. 

Additionally, closed loops are periodic: $\mathbf{X}_-(\sigma_- + 2\pi) = \mathbf{X}_-(\sigma_-)$, $ \mathbf{X}_+(\sigma_+ + 2\pi) = \mathbf{X}_+(\sigma_+).$
From this we see that the motion of the loop is also periodic, but with half the period because $\mathbf{x}(\sigma + L/2, t + L/2) = \mathbf{x}(\sigma, t)$.

Equations \eqref{eq:v1} and \eqref{eq:v2} imply the
following constraint,
\begin{equation}\label{eq:virasoro}
|\mathbf{X}_-'|^2=|\mathbf{X}_+'|^2=1.
\end{equation}
This Virasoro constraint \cite{Stott2017} requires the
left and right moving tangent vectors to have unit
magnitude everywhere along the loop. It plays an
important role in what we call the Virasoro cascade,
which arises in the phase expansion discussed in
Sec.~\ref{sec:coincidentband}. 

\begin{figure}[!htbp]
  \centering
  \includegraphics[width=\columnwidth]{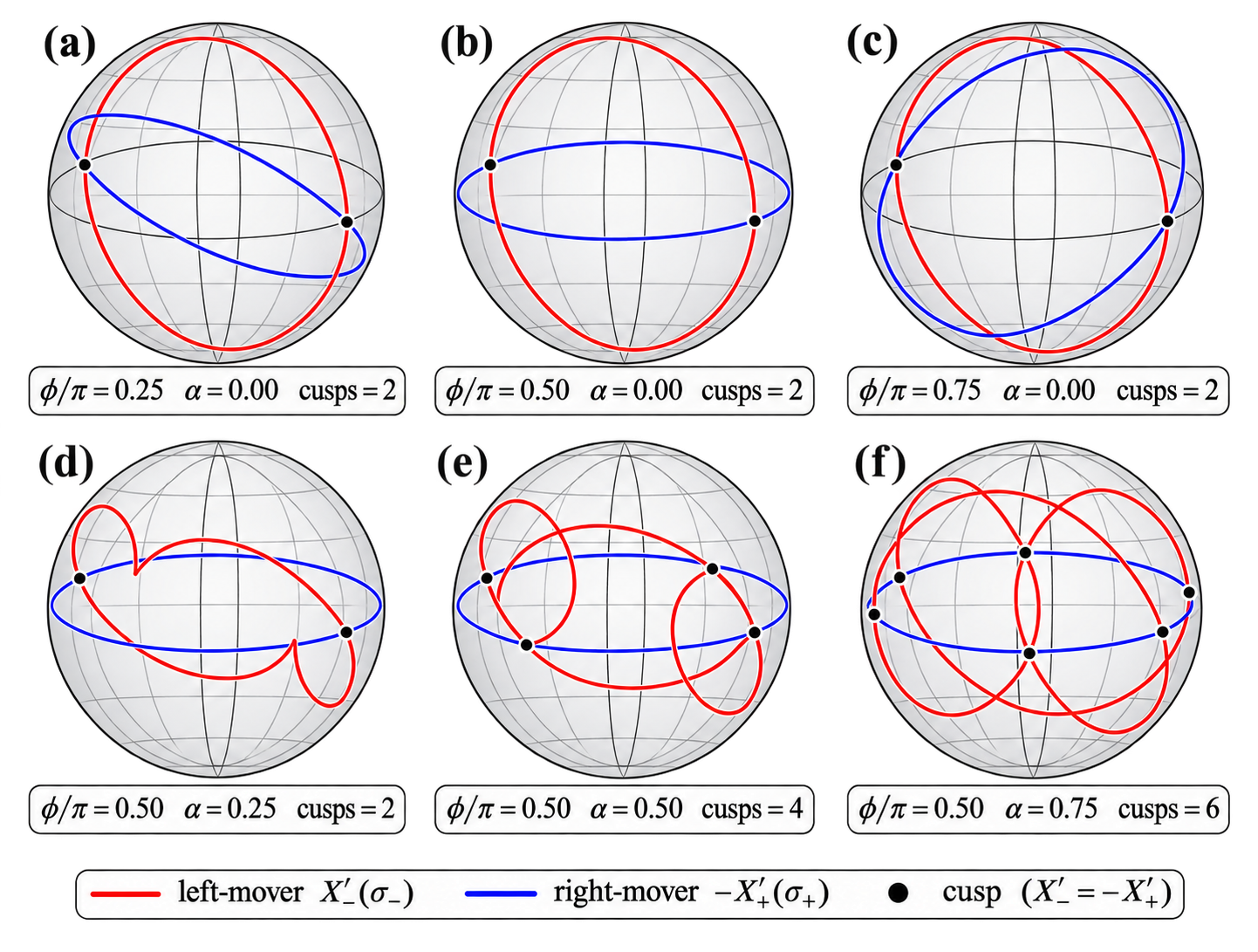}
  \caption{
Kibble--Turok tangent spheres for the loop family in Eq.~\eqref{eq:vv85_2_9}. The left-mover tangent $\mathbf{X}_-'(\sigma_-)$ is shown in coral, and the negated right-mover tangent $-\mathbf{X}_+'(\sigma_+)$ in blue. Cusps occur when the curves cross, $\mathbf{X}_-'=-\mathbf{X}_+'$, and are marked with dots and circles. The top row has fixed $\alpha=0$ and varies $\phi/\pi=0.25,0.50,0.75$, resulting in $2$ cusps per period. The bottom row fixes $\phi/\pi=0.50$ and increases $\alpha$ as $\alpha=0.25,0.50,0.75$, which changes the cusp count from $2$ to $4$ to $6$.
}
  \label{fig:tangentsphere}
\end{figure}

The Kibble--Turok sphere represents the unit mover tangent vectors $\mathbf{X}_\pm'$ as curves on a unit sphere. Cusps form where $\mathbf{X}_-'(\sigma_-^*)=-\mathbf{X}_+'(\sigma_+^*)$, corresponding to intersections of the left mover curve with the negated right mover curve, as shown in Fig.~\ref{fig:tangentsphere}. 

A simple solution to this set of equations is the Kibble--Turok family of loops \cite{Kibble1982} given by
\begin{equation}
\begin{aligned}
\mathbf{x} = \frac{L}{4\pi} \Big(
  &\hat{\mathbf{e}}_1\left[(1-\alpha)\sin\sigma_- + \tfrac{1}{3}\alpha\sin 3\sigma_- + \sin\sigma_+\right] \\
  &- \hat{\mathbf{e}}_2\left[(1-\alpha)\cos\sigma_- + \tfrac{1}{3}\alpha\cos 3\sigma_- + \cos\phi\cos\sigma_+\right] \\
  &- \hat{\mathbf{e}}_3\left\{2[\alpha(1-\alpha)]^{1/2}\cos\sigma_- + \sin\phi\cos\sigma_+\right\}
\Big).
\end{aligned}
\label{eq:vv85_2_9}
\end{equation}
Here $\hat{\mathbf{e}}_i$ are unit vectors along the Cartesian axes, and a given trajectory
is specified by the constants $\alpha$
and $\phi$, where $0 \le \alpha \le 1$ and $0 \le \phi \le \pi$.
These trajectories have the important property that the loops are not self-intersecting.

The loop angle, $\phi$, describes the relative orientation between the two mover curves, and $\alpha$ controls the number of crossings on the Kibble-Turok sphere by adjusting the curvature of one of the movers as shown in Fig.~\ref{fig:tangentsphere}. These two parameters control how many and how closely cusps form in a given period by changing the number and locations of intersections of the two movers. Adjusting these parameters changes when $\mathbf{X}_-'(\sigma_-) = -\mathbf{X}_+'(\sigma_+)$, which is the condition for cusps to form.

In the present work, we will confine our attention to the case $\alpha = 0$, leaving the general Kibble-Turok trajectories for a future investigation.  When $\alpha = 0$,
we obtain the family of string loops
examined by Vachaspati and Vilenkin in Ref. 
\cite{Vachaspati1985}. Setting $\alpha=0$ in Eq.~\eqref{eq:vv85_2_9} removes the higher-harmonic and out-of-plane contributions from the left mover, so that both mover curves become great circles on the Kibble--Turok sphere. The remaining parameter, $\phi$, sets their relative orientation. Rewriting the resulting trajectory in terms of $\sigma$, $t$, and $\phi$ gives
\begin{equation}\label{eq:VVzerotraj}
\begin{aligned}
    \mathbf{x} = \frac{L}{2\pi} \Big\{ &\hat{\mathbf{e}}_1 \sin\frac{2\pi\sigma}{L} \cos\frac{2\pi t}{L} \\
    + &\hat{\mathbf{e}}_2 \cos\frac{\phi}{2} \cos\frac{2\pi\sigma}{L} \cos\frac{2\pi t}{L} \\
    + &\hat{\mathbf{e}}_3 \sin\frac{\phi}{2} \sin\frac{2\pi\sigma}{L} \sin\frac{2\pi t}{L} \Big\}.
\end{aligned}
\end{equation}
These loops, shown in Fig.~\ref{fig:tangentsphere}, represent movers that are strict unit circles, oriented by the angle between them, $\phi$. Following the convention of Ref. \cite{Vachaspati1985}, loops with $\phi = 0$ form nearly completely planar rings that shrink and expand, and $\phi = \pi$ loops form a rotating double-ribbon structure that has cusps continuously firing like a lighthouse.  We will refer to the trajectories specified by Eq. (\ref{eq:VVzerotraj}) as Vachaspati-Vilenkin loops.

Points on a loop move with velocity $\dot {\mathbf{x}}$ given by
\begin{subequations}\label{eq:xvelocity}
\begin{align}
\dot{\mathbf{x}} &= \frac{1}{2}\left[\mathbf{X}_+'(\sigma_+)-\mathbf{X}_-'(\sigma_-)\right], \label{eq:xvelocity_a}\\
|\dot{\mathbf{x}}| &= \sqrt{\tfrac{1}{2}\left(1-\mathbf{X}_-'\cdot\mathbf{X}_+'\right)}, \label{eq:xvelocity_b}
\end{align}
\end{subequations}
where we have used the Virasoro constraint from Eq.~(\ref{eq:virasoro}).  A cusp occurs where $\mathbf{X}_-'=-\mathbf{X}_+'$ and $|\dot{\mathbf{x}}|=1$. The direction of $\dot{\mathbf{x}}$ at the cusp determines the direction, $\hat{\mathbf{k}}$, of the beamed gravitational radiation.

With these trajectories defined, we can now perform the $P_n$ calculation to get the total power emitted at each harmonic, analyze the asymptotic structure of $P_n$ vs. $n$, and calculate the gravitational radiation efficiency, $\gamma$.

\section{Gravitational Radiation}\label{sec:gravrad}

Cosmic strings are characterized by the string tension $\mu$, which is equal to the energy per unit length.
This is usually expressed in terms of the
dimensionless quantity $G\mu \sim \left({\eta}/{m_{pl}}\right)^2$, where $\eta$ is the energy scale of the phase transition, $m_{pl}$ is the Planck mass, and  $G$ is the gravitational constant \cite{Vilenkin1994}.  For a GUT scale phase transition with $\eta\sim10^{16}\,\mathrm{GeV}$, the characteristic string tension is $G\mu\sim10^{-6}$. However, pulsar timing array observations place substantially tighter, model-dependent constraints on cosmic strings. The NANOGrav 15-year analysis finds bounds of order $G\mu\lesssim10^{-10}$ for certain stable Nambu--Goto string network models, while the limits can be considerably weaker if only a fraction of loops survive long enough to radiate gravitational waves \cite{NANOGrav2023NewPhysics,KumeHindmarsh2024}.

We define $P_n$ as the dimensionless power coefficient at harmonic $n$, so the physical power emitted in that harmonic is $G\mu^2P_n$. The total radiative efficiency is
\begin{equation}\label{eq:gamma}
-\frac{dE}{dt}=G\mu^2\sum_{n=1}^{\infty}P_n=\gamma G\mu^2,
\qquad \gamma=\sum_{n=1}^{\infty}P_n.
\end{equation}
in units where $\hbar=c=1$ \cite{Vachaspati1985, Turok1984}. The string tension governs the overall lifetime of a loop, $\tau \sim {L}/{\gamma G\mu} \sim {M}/{|\dot E|}$. 

The stochastic gravitational wave background (SGWB) from cosmic strings is produced by the combined radiation of loops throughout the history of the universe. Its amplitude depends on the string tension $G\mu$, the number and sizes of loops at each epoch, and the gravitational radiation emitted at each harmonic \cite{Auclair2023}. The present-day gravitational wave energy density per logarithmic frequency interval, normalized to the critical density $\rho_c$, is written as
\begin{equation}\label{eq:gwdensity}
    \Omega_{\rm GW}(\ln f) = \frac{1}{\rho_c} G\mu^2 \sum_{n=1}^{\infty} P_n \frac{2n}{f} \int_0^{t_0} \frac{dt}
    {(1+z)^5} N(L_n,t),
\end{equation}
Here $P_n$ is the dimensionless power emitted in the $n$th harmonic, $N(L_n,t)$ is the number density of loops of length $L_n$ at cosmic time $t$, and $z$ is the corresponding redshift. A loop emitting at harmonic $n$ contributes to the observed frequency $f$ when its length is $L_n=2n/[(1+z)f]$. The factor $(1+z)^{-5}$ accounts for cosmological redshifting in this expression. The integral sums the contributions from loops over cosmic history, while the sum over $n$ includes their full harmonic radiation spectra. 

The predicted SGWB depends strongly on the shape of the harmonic power spectrum $P_n$, which determines how a loop distributes its gravitational radiation across frequencies. Different spectral slopes change the relative contributions of low and high harmonics to $\Omega_{\rm GW}(f)$, potentially altering both its amplitude and frequency dependence. Accurately determining $P_n$ is therefore essential for predicting the gravitational wave background from a given population of cosmic string loops. In this work, we investigate how the geometry of a loop changes its harmonic spectrum, particularly near configurations where the conventional $P_n\propto n^{-4/3}$ cusp scaling breaks down.

To calculate $P_n$ for Vachaspati--Vilenkin loops, we follow Ref. \cite{Vachaspati1985}, beginning with the stress-energy tensor
\begin{equation}
    T^{\mu\nu}(\mathbf{x},t) = \mu \int d\sigma \left( \dot{x}^\mu \dot{x}^\nu
- x'^\mu x'^\nu \right) \delta^{(3)}\!\left(\mathbf{x} - \mathbf{x}(\sigma,t)\right).
    \label{eq:e-mtensor}
\end{equation}
The energy-momentum tensor in momentum-frequency space is given by
\begin{equation} \label{eq:momfreq}
    T_{\mu\nu}(\omega_n,\mathbf{k})
=
\frac{2}{L}
\int_{0}^{L/2} dt \, e^{i \omega_n t}
\int d^3x \, e^{-i \mathbf{k} \cdot \mathbf{x}}
\, T_{\mu\nu}(\mathbf{x}, t)
\end{equation}
Performing a Fourier expansion on $\mathbf{X}_-$ and $\mathbf{X}_+$, the physical gravitational power emitted per unit solid angle is
\begin{equation} \label{eq:powerangle}
\frac{d\mathcal{P}_n}{d\Omega} = \frac{G\omega_n^2}{\pi} \left[ T^*_{\mu\nu}(\omega_n, \mathbf{k})
T^{\mu\nu}(\omega_n, \mathbf{k}) - \frac{1}{2} \left| T^\nu_\nu(\omega_n, \mathbf{k})
\right|^2 \right].
\end{equation}
Here, $d\mathcal{P}_n/d\Omega$ is the physical power emitted per unit solid angle at angular frequency $\omega_n = |\mathbf{k}| = 4\pi n/L$ in the direction $\mathbf{k}$. We use the equations above as the basis for our numerical integration kernel, described in Sec.~\ref{sec:numerics}. 

We now outline the basis of the multipoint method developed by Suresh and Chernoff \cite{Suresh2024}, which approximates the mover integrals by summing contributions from stationary and nearly stationary points of the phase. The power per harmonic, $P_n$, is constructed from the one-dimensional Fourier integrals in Eq.~\eqref{eq:momfreq}, which factorize into contributions from the left-moving ($\mathbf{X}_-$) and right-moving ($\mathbf{X}_+$) modes. Their tangent vectors trace curves on the Kibble--Turok sphere. 

The multipoint method evaluates the individual mover integrals appearing in Eq.~\eqref{eq:powerangle}, which take the form
\begin{equation}
\label{eq:moverint}
\begin{aligned}
I_-^{\mu}(n,\hat{\mathbf{k}})
&= \int_0^{2\pi} \mathbf{X}_-'^{\mu}(\sigma_-)
   e^{-in\Phi_-(\sigma_-)}\,d\sigma_-,\\
\Phi_-(\sigma_-)
&= \sigma_-+\hat{\mathbf{k}}\cdot\mathbf{X}_-(\sigma_-),
\end{aligned}
\end{equation}
similarly for $I_+$ with $\Phi_+(\sigma_+) = \sigma_+-\hat{\mathbf{k}} \cdot \mathbf{X}_+(\sigma_+)$.  
These integrals are highly oscillatory, especially at large harmonics.

The stress energy tensor is proportional to the symmetric product of these integrals, i.e.,
\begin{equation} \label{eq:symmproduct}
    T_{ij} \propto I_-^{i}I_+^{j} + I_-^{j} I_+^{i}.
\end{equation}
After dividing out the overall factor $G\mu^2$, the angular dependence of the dimensionless harmonic power can be written schematically as
\begin{equation}\label{eq:poweranglemp}
    \frac{dP_n}{d\Omega} \propto n^2|\Lambda(\hat{\mathbf{k}})T|^2 \sim n^2|I_-^{\perp}|^2 |I_+^{\perp}|^2,
\end{equation}
where $\Lambda$ is the transverse traceless projector, following the convention of \cite{Damour2000, Damour2001}. The product of the squared transverse mover amplitudes gives the characteristic scaling of the angular power but does not capture the full polarization dependence of the TT projection. The interference contribution is retained explicitly in Burden's expression, Eq.~\eqref{eq:burden}, and becomes particularly important in the coincident ribbon regime. 

The integral, $dP_n/d\Omega$, is appreciable only when $I_{\pm}^{\perp}$ are also both appreciable, which occurs at the stationary points where the first derivative of the phase in \eqref{eq:moverint} is zero. The moments when the phases are stationary contribute the most to these integrals as the contributions from the phases at these points add instead of canceling.

For these calculations, we will focus on the left mover $X_-$; the calculation for $X_+$ is the same up to a change in sign. The first derivative of the left mover phase is
\begin{equation} \label{eq:phase1std}
    \Phi_-'(\sigma_-^*) = 1 + \hat{\mathbf{k}} \cdot \mathbf{X}_-'(\sigma_-^*) = 0,
\end{equation}
where $\sigma_-^*$ is the critical point. Since $|\mathbf{X}_-'| = |\hat{\mathbf{k}}| = 1$, this condition forces $\mathbf{X}_-'(\sigma_-^*) = - \hat{\mathbf{k}}$.

Our initial numerical calculations evaluated Eq.~\eqref{eq:powerangle}
for the Vachaspati--Vilenkin trajectories
directly. Numerical convergence is achieved for generic interior values of $\phi$, but increasingly higher resolution is required as $\phi$ approaches $0$ or $\pi$, particularly at large harmonics. This is a result of the narrowing mover ribbon widths and their changing overlap geometry, as explained in Sec.~\ref{sec:coincidentband}.

For the Vachaspati-Vilenkin loops, the calculation can instead
be reduced using the analytic formulation of Burden
\cite{Burden1985}. This form is substantially less computationally
expensive and is therefore used for the production spectra presented
below. Where the direct calculation is sufficiently resolved, the two
methods agree, providing an independent numerical check of the Burden
implementation.

We compare our numerical integrator with Burden's closed form expression for $\alpha=0$ and $M=N=1$ \cite{Burden1985}, expressed in the dimensionless $P_n$ normalization used throughout this paper (a factor of $4\pi^2$ above the reduced angular kernel),
\begin{equation}
\begin{aligned}
\frac{dP_n}{d\Omega} = 8\pi n^2\Big[ &\left( \cot\theta_-\cot\theta_+\,J_n^-J_n^+ - J_n^{\prime-}J_n^{\prime+} \right)^2 \\ +&\left( \cot\theta_-\,J_n^-J_n^{\prime+} - \cot\theta_+\,J_n^{\prime-}J_n^+ \right)^2 \Big],
\end{aligned}
\label{eq:burden}
\end{equation}
where $J_n^\pm\equiv J_n(n\sin\theta_\pm)$ and $J_n^{\prime\pm}\equiv J_n'(n\sin\theta_\pm)$, where $J_n$ is the Bessel function of the first kind of order $n$, and the prime denotes differentiation with respect to its argument. The angles $\theta_\pm$ are measured between the observation direction $\hat{\mathbf{k}}$ and the normals to the respective mover planes.

The total power at harmonic $n$ is obtained by integrating over the solid angle,
\begin{equation}
P_n=\int_{4\pi}\frac{dP_n}{d\Omega}\,d\Omega.
\label{eq:burdenintegrated}
\end{equation}
Burden's formulation reduces the oscillatory Fourier integrals to Bessel functions, leaving only the angular integration to be evaluated numerically. This reduction applies specifically to the Vachaspati-Vilenkin loops; for
the Kibble-Turok loops with $\alpha\neq0$, the more general Fourier-tensor formulation must be used.

As this is a preliminary calculation, we ignore the effects of gravitational back reaction, in which the outgoing gravitational radiation alters the trajectory of the string. These effects and their impact on the SGWB are discussed in detail in Refs. \cite{Wachter2025, Wachter2026, Wachter2017a}.  We leave this calculation for the Vachaspati-Vilenkin trajectories to future work.

\section{Numerical Power Spectra}
\label{sec:numerics}

We employ two independent numerical approaches to calculate the harmonic spectra, $P_n$. Our original integration kernel, \texttt{colv2}, evaluates the Fourier components of the string stress-energy tensor following Vachaspati and Vilenkin \cite{Vachaspati1985}. These calculations initially revealed departures from the expected spectral scaling, motivating an independent calculation using Burden's exact Bessel-function formulation \cite{Burden1985}. Agreement between the two methods provides a numerical consistency check, while Burden's computationally less expensive formulation is used to generate the production spectra presented below. The general Fourier-tensor integrator remains important for extending these calculations to the $\alpha\neq0$ family, where the simple Bessel-function reduction is no longer available.

Using a non-uniform fast Fourier transform (NUFFT) our numerical calculation evaluates the Fourier components of the loop stress-energy tensor from Eqs.~\eqref{eq:e-mtensor}--\eqref{eq:powerangle} introduced in the previous section. Because this calculation is based directly on the general Kibble--Turok trajectory, the method is not restricted in principle to $\alpha=0$. In the present work, however, we specialize to the Vachaspati-Vilenkin family; computations for $\alpha\neq0$ will be a part of future work.

Our initial steps followed the work of \cite{Vachaspati1985}. We found that the azimuthal dependence of the radiation requires careful treatment. Vachaspati and Vilenkin evaluated the radiation using Bessel function approximations, but the two mover planes are generally inclined relative to one another, so the combined radiation pattern is not azimuthally symmetric. Burden's calculation retains the angular dependence of both movers, which may explain the difference in the reported total power. This is seen in Fig.~2, where Vachaspati and Vilenkin's calculations are systematically higher than both Burden's calculation and our numerical integrator, dubbed ``colv2''. We therefore use Burden's exact expression throughout this work, as it agrees with our independent numerical calculations and preserves the full angular dependence of the radiation. The relative orientation of the mover ribbons, including the reversal between the two endpoint configurations, is discussed in detail in Section V.

At large harmonic numbers, the gravitational radiation becomes increasingly concentrated around the cusp directions, with a characteristic angular width scaling as $n^{-1/3}$. Consequently, a uniform angular grid becomes insufficient to resolve the radiation at high harmonics. To address this, our numerical integration uses a background angular grid supplemented by higher-resolution integration around each cusp. The contribution from these refined regions replaces the corresponding background contribution, avoiding double counting. Thus, the quoted $120\times120$ and $240\times240$ resolutions refer only to the background grid, while the radiation beams are resolved separately.

For the production spectra, we instead integrate Burden's exact expression using angular coordinates aligned with one of the mover ribbons. This allows the increasingly narrow radiation region to be resolved directly. We independently increase the angular resolution in both directions until successive calculations agree to a relative tolerance of $10^{-5}$. This provides a numerical convergence check across the harmonic range considered.

\begin{figure}[!htbp]
\centering
\includegraphics[width=\columnwidth]{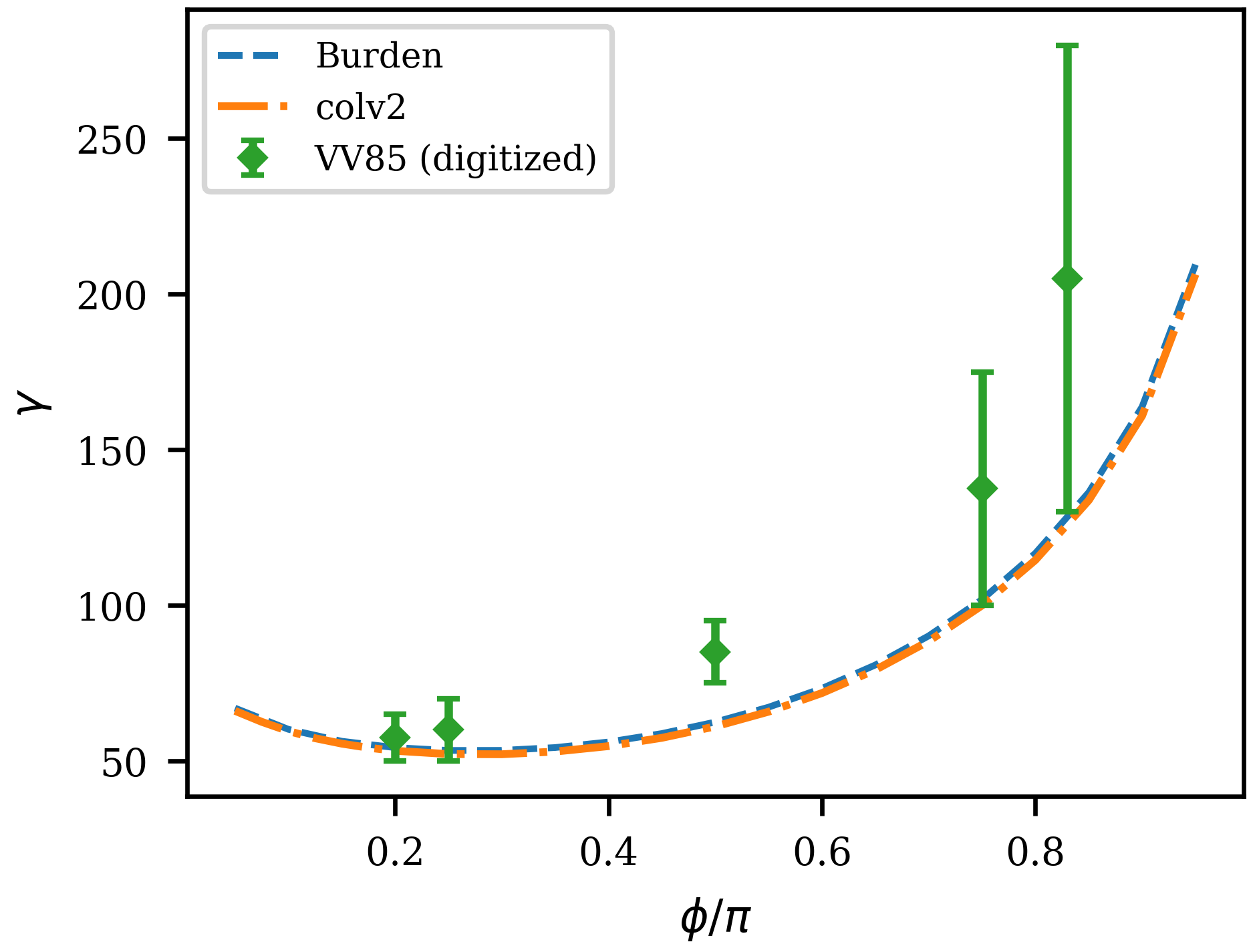}
\caption{Gravitational radiation efficiency $\gamma$ across the $\alpha=0$ Vachaspati-Vilenkin family as a function of $\phi$. We show the spectra truncated at $n=10^5$ for both Burden's exact calculation and our \texttt{colv2} integration, allowing a direct comparison without introducing an asymptotic tail correction. The omitted high-harmonic tail produces only a small correction over the range shown. Also included are the values reported by Vachaspati and Vilenkin~\cite{Vachaspati1985}.}
\label{fig:gammavphi}
\end{figure}

\begin{figure}[!htbp]
\centering
\includegraphics[width=\columnwidth]{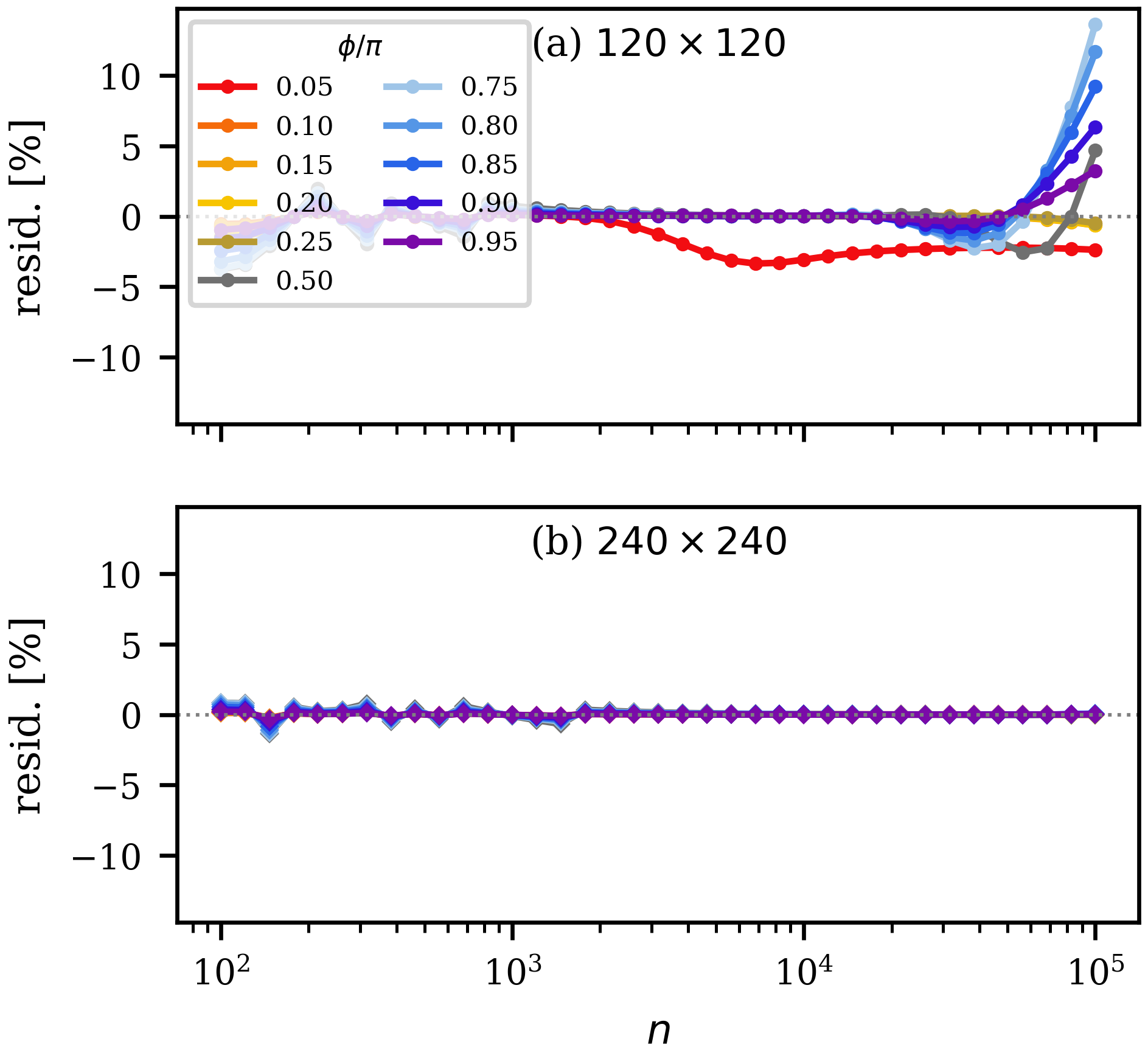}
\caption{Fractional residual $100(P_n^{\rm colv2}/P_n^{\rm Burden}-1)$ between our numerical integration and Burden's closed-form calculation across the $\alpha=0$ Vachaspati-Vilenkin family. Panel (a) uses a $120\times120$ background angular grid, while panel (b) increases the resolution to $240\times240$. The higher resolution substantially reduces the residuals at large harmonic numbers. Both calculations use additional angular refinement to resolve the increasingly narrow radiation regions, so the background grid spacing alone does not determine the accuracy of the integration.}
\label{fig:validation}
\end{figure}

We validate our numerical integrator, \texttt{colv2}, against Burden's closed-form expression in Eq.~\eqref{eq:burden}. Figure~\ref{fig:validation} compares the fractional residuals at background angular resolutions of $120\times120$ and $240\times240$. Increasing the resolution eliminates the high-harmonic drift observed in the lower-resolution calculation, with residuals below $0.08\%$ at $n=10^5$ for the angles shown.

\begin{figure*}[!t]
\centering
\begin{minipage}[t]{0.48\textwidth}
\centering
\includegraphics[width=\linewidth]{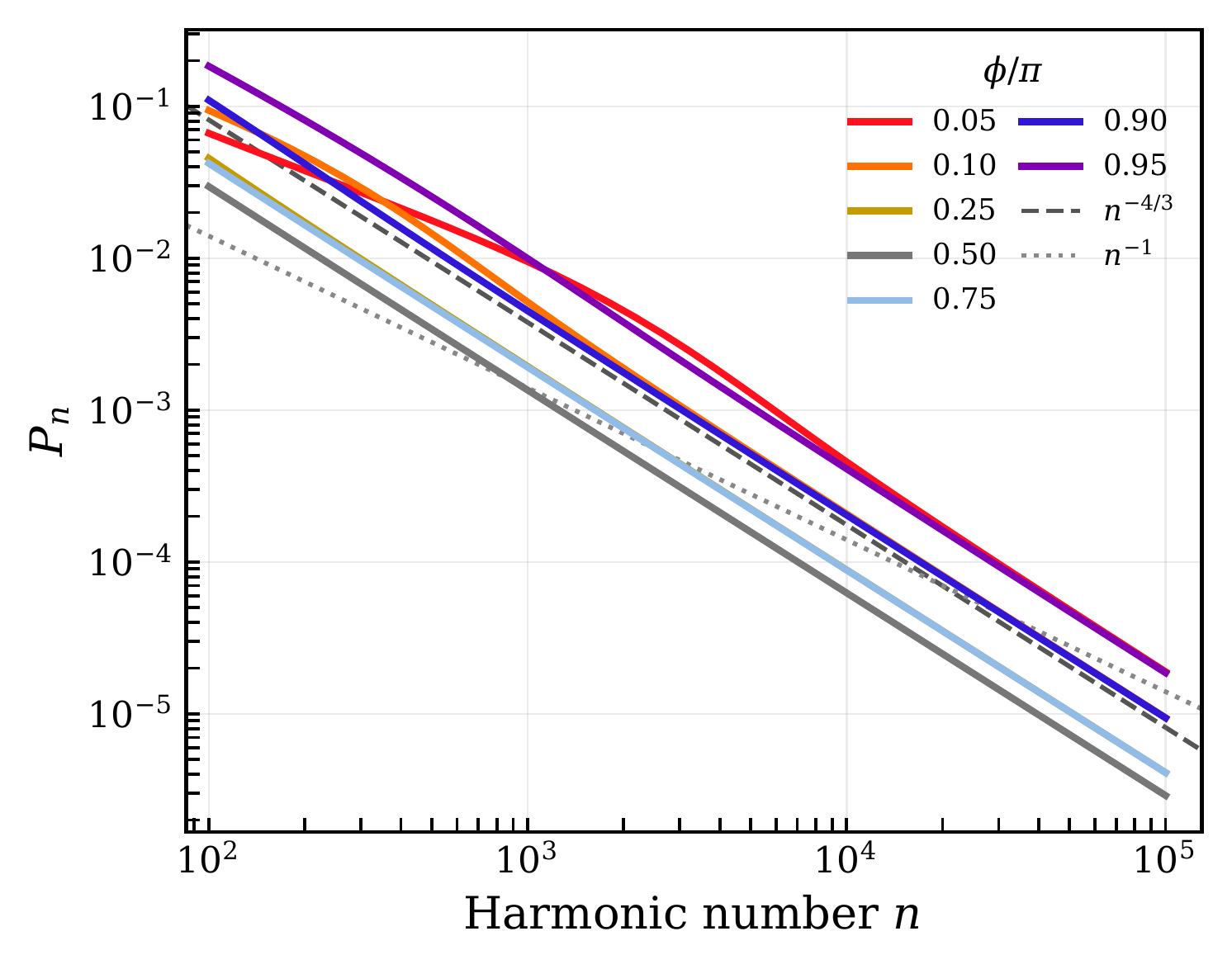}
\end{minipage}\hfill
\begin{minipage}[t]{0.48\textwidth}
\centering
\includegraphics[width=\linewidth]{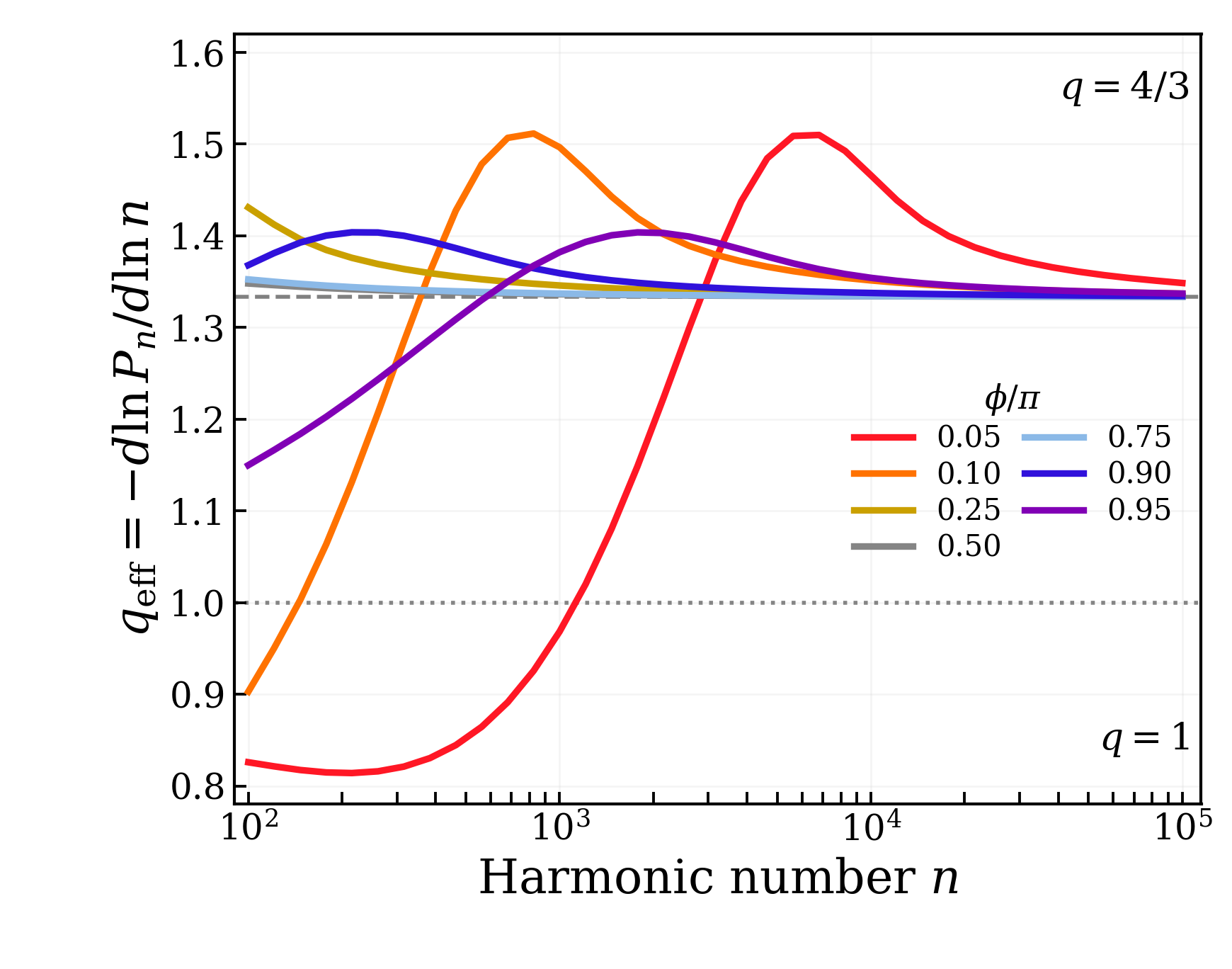}
\end{minipage}
\caption{Representative harmonic spectra of the $\alpha=0$ Vachaspati--Vilenkin family (left) and the corresponding effective spectral index $q_{\rm eff}=-d\ln P_n/d\ln n$ (right), calculated from the Burden-normalized numerical data. Colors identify the same values of $\phi/\pi$ in both panels. The power-spectrum reference lines show $n^{-1}$ and $n^{-4/3}$ scaling; the effective-index reference lines indicate $q_{\rm eff}=1$ and $4/3$. The derivative is evaluated from the sampled spectra, without smoothing.}
\label{fig:spectra}
\end{figure*}

For the $\alpha=0$ family, the harmonic spectra exhibit a geometry dependent crossover between the coincident ribbon and generic cusp behavior. Figure~\ref{fig:spectra} places representative $P_n$ curves alongside their logarithmic slopes, so that changes in the power law can be compared directly at the same values of $n$ and $\phi$. At generic interior angles the spectra approach the canonical $P_n\propto n^{-4/3}$ law, while near the endpoints the approach to this asymptote is delayed. The full-width reference lines indicate slopes rather than fitted amplitudes.

We define the effective spectral index by
\begin{equation}
q_{\rm eff}(n,\phi)=-\frac{d\ln P_n(n,\phi)}{d\ln n}.
\end{equation}
Thus $P_n\propto n^{-1}$ corresponds to $q_{\rm eff}=1$, whereas $P_n\propto n^{-4/3}$ corresponds to $q_{\rm eff}=4/3$. In Fig.~\ref{fig:spectra}, the effective-index panel makes the transition and any nonmonotonic approach to the asymptotic exponent more apparent than the spectra alone.

\begin{figure*}[!t]
\centering
\begin{minipage}[t]{0.48\textwidth}
\centering
\includegraphics[width=\linewidth]{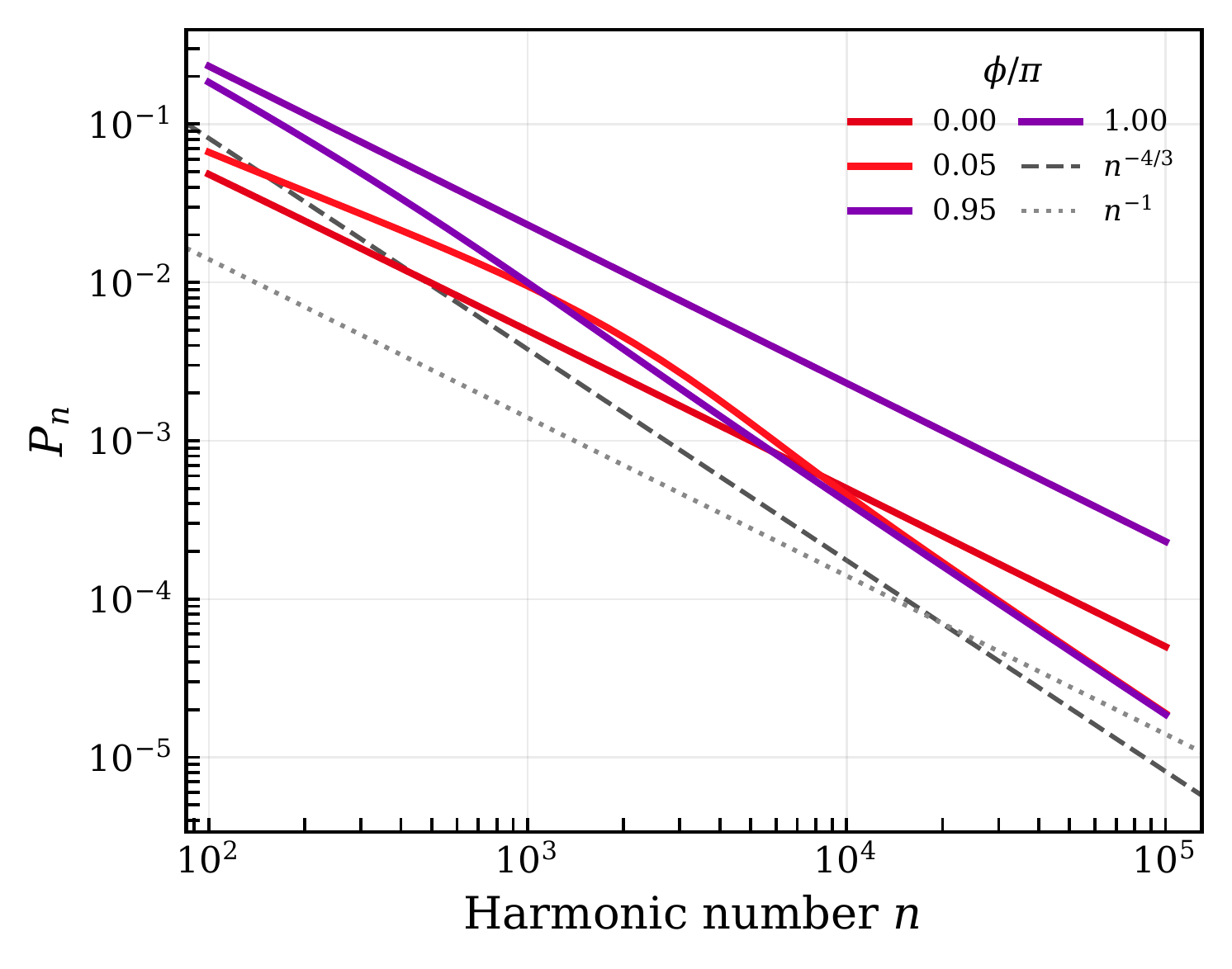}
\end{minipage}
\hfill
\begin{minipage}[t]{0.48\textwidth}
\centering
\includegraphics[width=\linewidth]{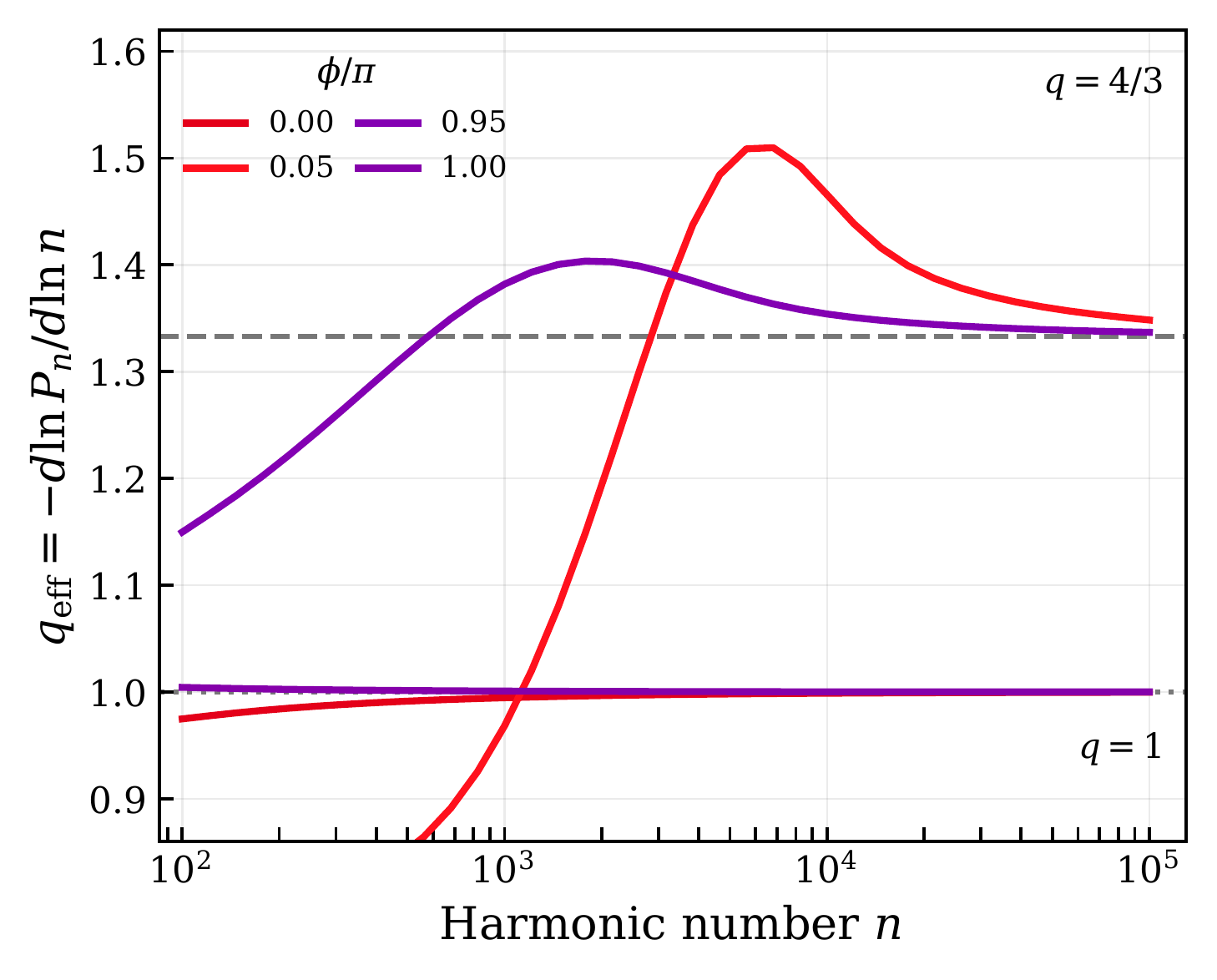}
\end{minipage}
\caption{Power spectra (left) and effective spectral indices (right) for the endpoint configurations and nearby angles $\phi/\pi=0,\,0.05,\,0.95,\,1$, calculated using Burden's exact expression. At the exact endpoints, the spectra follow $P_n\propto n^{-1}$, corresponding to $q_{\mathrm{eff}}\to1$. For nonzero angular separations, the spectra eventually cross over toward the canonical cusp scaling $P_n\propto n^{-4/3}$, corresponding to $q_{\mathrm{eff}}\to4/3$. The dashed gray lines indicate the reference scalings.}
\label{fig:endpointspectra}
\end{figure*}

Figure~\ref{fig:endpointspectra} isolates the endpoint configurations and the closest nonzero angles in the current data grid. At $\phi=0$ and $\phi=\pi$, the coincident mover ribbons give a persistent $n^{-1}$ spectrum, so $q_{\rm eff}\to1$ rather than $4/3$. By contrast, any fixed $0<\phi<\pi$ ultimately enters the resolved-cusp regime at sufficiently large harmonic number. The $\phi/\pi=0.05$ and $0.95$ curves illustrate the onset of this distinction, but an additional, finer angular scan would be required to resolve an extended near-endpoint $q_{\rm eff}\simeq1$ plateau for small nonzero $\phi$.

Vachaspati and Vilenkin showed that their high-frequency $P_n\propto n^{-4/3}$ asymptote is reached only for $n\gg|\sin\phi|^{-3}$~\cite{Vachaspati1985}, implying that the crossover is pushed to progressively higher harmonics as $\phi$ approaches either endpoint. We quantify this crossover using the effective slope in Sec.~\ref{sec:scaling}.

The anomalous scaling near the extreme Vachaspati-Vilenkin geometries is not entirely absent from previous works. Additionally, the cusp analysis of Damour and Vilenkin \cite{Damour2001} describes the radiation produced by transverse intersections of the two movers. Neither treatment, however, identifies the limiting geometry in which the mover ribbons themselves become coincident. Our result distinguishes this limit from an ordinary cusp: the local radiation retains the same fold structure, but its angular support changes from a localized two-dimensional overlap to an extended ribbon on the sky. It is this change in the geometry of the emitting region that produces the $P_n\propto n^{-1}$ coincident-ribbon endpoint limit. Thus the extreme-angle behavior is not simply a delayed approach to the usual cusp spectrum; at $\phi=0,\pi$ it represents a distinct asymptotic limit that persists to arbitrarily large $n$.

In the next section, we derive this limit by relating the angular width of the mover ribbons to their relative separation.


\section{The Coincident-Ribbon Regime}
\label{sec:coincidentband}


To understand the anomalous scaling regions, we first quantify the angular width of the radiation ribbon associated with an individual mover. Each mover defines a curve on the Kibble--Turok sphere, surrounded by a finite-width region of appreciable radiation. The widths of these ribbons and their relative orientation determine where their radiation overlaps, consistent with the angular beaming and stationary-phase descriptions of \cite{Damour2001,Suresh2024,Auclair2026}. In the limiting geometries where the two ribbons coincide, this overlap extends along the shared curve, giving rise to the exact coincident-ribbon limit within the broader coincident-ribbon regime. We characterize the angular structure of these ribbons using the Airy profile of Eq.~\eqref{eq:airyprofile}, following the local stationary-phase treatment discussed in \cite{Suresh2024}. This recovers the familiar $n^{-1/3}$ angular scaling of cusp radiation \cite{Damour2001}, while retaining the angular dependence of the radiation profile near the ribbon edges.

Previous treatments have described the angular extent of cusp radiation using separate asymptotic approximations \cite{Vachaspati1985}, or a sharp angular cutoff \cite{Damour2001}. Here, we use the Airy function to obtain a continuous angular profile that describes both the central radiation region and its exponential suppression away from the mover ribbon. This formulation also retains the dependence on the observation azimuth, $\beta_-$, explicitly distinguishing angular displacements along the mover ribbon from those transverse to it.

This Airy profile description is not a completely separate description from the Bessel function representation in \cite{Vachaspati1985} as the Airy function is a Bessel function of order $1/3$ \cite{DLMF}, and the Airy/ribbon description gives the amplitude of the emitted radiation while the Bessel function approach does not. 
These works both calculate the characteristic angular scaling of the mover ribbon width as
\begin{equation}
    \Delta\theta_n \sim n^{-1/3},
\end{equation}
which we now derive explicitly.

Near a stationary point, the first nonzero term in the Taylor expansion of the phase of the mover integral from Eq.~\eqref{eq:moverint} is cubic, and the phase takes the canonical Airy form
\begin{equation}\label{eq:airyphase}
    \Phi(x;\lambda) = \tfrac{1}{3}x^3 - \lambda x,
\end{equation}
where $x$ is the local integration variable and $\lambda$ is the unfolding parameter that controls the separation of the stationary points. The value of $\lambda$ depends on the observation direction, as we determine below.

The first non-zero term being cubic comes from the Taylor expansion of the mover phase, $\Phi_-(\sigma_-)$, from Eq.~\eqref{eq:moverint} about a stationary point $\sigma_-^*$. Setting $\delta=\sigma_--\sigma_-^*$, the expansion is
\begin{equation}\label{eq:localphaseexpansion}
\Phi_-(\sigma_-^*+\delta)
=\Phi_-(\sigma_-^*)+\frac{c_2}{2}\delta^2
+\frac{c_3}{6}\delta^3+\mathcal{O}(\delta^4),
\end{equation}
where the linear term vanishes because $\Phi_-'(\sigma_-^*)=0$.

The direction of the movers determines the direction of propagation, $\hat{\mathbf{k}}$, for the out-going gravitational radiation. For the left-hand mover, $\mathbf{X}_-'(\sigma_-^*)=-\hat{\mathbf{k}}$. Differentiating the Virasoro constraint, $|\mathbf{X}_-'|^2=1$, gives $\mathbf{X}_-'\cdot\mathbf{X}_-''=0$ and $\mathbf{X}_-'\cdot\mathbf{X}_-'''=-|\mathbf{X}_-''|^2$. Evaluating these identities at the stationary point, we obtain

\begin{equation}\label{eq:localcubiccoeffs}
\begin{aligned}
c_2 &= \hat{\mathbf{k}}\cdot\mathbf{X}_-''(\sigma_-^*)=0,\\
c_3 &= \hat{\mathbf{k}}\cdot\mathbf{X}_-'''(\sigma_-^*)=|\mathbf{X}_-''(\sigma_-^*)|^2.
\end{aligned}
\end{equation}

The quadratic coefficient, $c_2$, vanishes. For a generic stationary point, $\mathbf{X}_-''(\sigma_-^*)\neq0$, and the leading nonconstant term in the local phase expansion is cubic \cite{Damour2001}. We now consider observation directions slightly displaced from $\hat{\mathbf{k}}$ to determine the angular width over which the mover contributes appreciably to the radiation.

For the canonical fold, $\lambda=0$ corresponds to the
coalescence of two stationary points. For $\lambda>0$,
two real stationary points produce oscillatory behavior,
while for $\lambda<0$, the stationary points become
complex and the Airy function decays exponentially,
as illustrated in the left panel of
Fig.~\ref{fig:tiltedairycomparison}.
As we show in Sec.~\ref{sec:beamwidth}, the physical
observation geometry of a cosmic string mover restricts
the unfolding parameter to $\lambda\leq0$ at leading
order. The radiation ribbon therefore samples only the
decaying branch of the Airy profile.

The corresponding mover integrals are of the form
\begin{equation}\label{eq:foldint}
    I_{\pm}(\lambda;n) = \int_{-\infty}^{\infty} e^{\,in\Phi_{\pm}(\lambda;x)}\,dx.
\end{equation}
At the center of the ribbon the separation between the stationary points is zero and $\lambda=0$. To eliminate $n$ in the exponent, we then substitute $x = n^{-1/3}w$, in which $dx = n^{-1/3}\,dw$.

Plugging in the phase from Eq.~\eqref{eq:airyphase} with the above substitutions yields
\begin{equation}\label{eq:foldcaustic}
    I(0;n) = n^{-1/3}\int_{-\infty}^{\infty} e^{\,iw^3/3}\,dw.
\end{equation}
This integral has the same form as the Airy function, 
\begin{align}\label{eq:airyfunction}
    \mathrm{Ai}(\lambda)
    &= \frac{1}{2\pi}\int_{-\infty}^{\infty} e^{i\left(\frac{1}{3}w^3 + \lambda w\right)} dw,
\end{align}
following the convention of \cite{Olver1974,Chester1957}. 

In our case, $\lambda=0$, and the Airy function evaluated at that point is
\begin{equation}\label{eq:airyzero}
    \mathrm{Ai}(0) = \frac{1}{3^{2/3}\,\Gamma\!\left(\tfrac{2}{3}\right)} \approx 0.355028\ldots
\end{equation} 
and its derivative,
\begin{equation}\label{eq:airyzeroprime}
    \mathrm{Ai'}(0) = -\frac{1}{3^{1/3}\,\Gamma\!\left(\tfrac{1}{3}\right)} \approx -0.258819\ldots
\end{equation}
So the integral for our mover becomes, 
\begin{equation}
\begin{aligned}
I(0;n)
&= n^{-1/3}
   \int_{-\infty}^{\infty}
   e^{iw^3/3}\,dw \\
&= 2\pi n^{-1/3}
   \operatorname{Ai}(0).
\end{aligned}
\label{eq:foldcausticAi}
\end{equation}
The scalar Airy integral scales as $n^{-1/3}$, but the radiative transverse components of the vector mover integrals acquire an additional suppression. Expanding the tangent vector about the stationary point gives
\begin{equation}
\mathbf{X}_-'(\sigma_-^*+\delta)=-\hat{\mathbf{k}}_0+\mathbf{X}_-''(\sigma_-^*)\delta+\mathcal{O}(\delta^2).
\end{equation}
The leading term is parallel to the central observation direction and is removed by the transverse projection. The next term is proportional to $\delta$, which scales as $n^{-1/3}$ within the cubic stationary phase region. Together with the integration width $d\delta\sim n^{-1/3}$, this gives the characteristic transverse scaling
\begin{equation}
I_\pm^\perp\sim n^{-2/3}.
\end{equation}
For observation directions displaced from the ribbon centerline by $\theta\sim n^{-1/3}$, the transverse projection of the leading tangent term is also of order $\theta$, giving the same scaling. The distinction between the scalar and transverse mover integrals is essential for the gravitational wave power scaling derived below.

The scalar Airy integral determines the characteristic width of the stationary phase region, while the transverse projection of the vector mover integral determines the physical radiative amplitude. To determine the angular width of the radiation ribbon, we now consider observation directions displaced from its centerline.

The ribbon width is calculated by considering how the power scales as you move from the
ribbon center. Under the same rescaling, $x=n^{-1/3}w$, the general
single-mover integral becomes

\begin{equation}
\begin{aligned}
I(\lambda;n)
&= n^{-1/3}
   \int_{-\infty}^{\infty}
   e^{i\left(\frac{w^3}{3}-n^{2/3}\lambda w\right)}\,dw \\
&= 2\pi n^{-1/3}
   \mathrm{Ai}\!\left(-n^{2/3}\lambda\right).
\end{aligned}
\label{eq:airyprofile}
\end{equation}
The ribbon width structure of the radiation therefore depends on the
single scaled combination $n^{2/3}\lambda$. We use this to define the
dimensionless transverse Airy coordinate.

The Airy profile varies on an order-unity scale in its argument, implying a characteristic width in \(\lambda\) given by
\[
n^{2/3}\Delta\lambda\sim 1,
\]
or equivalently,
\begin{equation}
    \Delta\lambda \sim n^{-2/3}.
\end{equation}
We therefore define the scaled transverse Airy coordinate
\begin{equation}
    t \equiv n^{2/3}\lambda,
\end{equation}
for which the single-mover profile has an $n$-independent characteristic
width,
\begin{equation}
    \Delta t \sim O(1).
\end{equation}

The Airy profile therefore gives the characteristic angular width
$\Delta\theta_n\sim n^{-1/3}$ of the radiation from each mover. The
corresponding cusp beam occupies a solid angle
$\Delta\Omega_n\sim(\Delta\theta_n)^2\sim n^{-2/3}$.
The transverse radiative mover contributions scale as $I_\pm^{\perp}\sim n^{-2/3}$. Plugging this into Eq.~\eqref{eq:poweranglemp}, with the explicit $n^2$ prefactor in the radiated power, recovers the canonical cusp spectrum,
\begin{equation}
\begin{aligned}
P_n
&\sim n^2\Delta\Omega_n
      |I_-^{\perp}|^2|I_+^{\perp}|^2 \\
&\sim n^2
      n^{-2/3}
      n^{-8/3} \\
&= n^{-4/3}.
\end{aligned}
\end{equation}

For generic cusps, the mover ribbons intersect transversely, giving an overlap area $\Delta\Omega_n\sim n^{-2/3}$ and recovering the familiar $n^{-4/3}$ spectrum. Near the endpoints, however, the ribbons enter the coincident-ribbon regime, extending their overlap along the longitudinal direction while the transverse width shrinks as $n^{-1/3}$. The common angular support therefore scales as
\begin{equation}
\begin{aligned}
P_n &\sim n^2\Delta\Omega_n |I_-^{\perp}|^2|I_+^{\perp}|^2 \\
&\sim n^2 n^{-1/3} n^{-8/3} \\
&= n^{-1}.
\end{aligned}
\end{equation}
which provides the $n^{-1}$ scaling of the Coincident-Ribbon Limit.
\subsection{Ribbon Width of a Single Mover}\label{sec:beamwidth}

Having established the general Airy structure near a stationary point, we now apply this framework to the physical geometry of a cosmic string ribbon. The Virasoro constraints from Eq.~\eqref{eq:virasoro} relate the unfolding parameter, $\lambda$, to the observation angle, $\theta$, allowing us to derive the angular radiation profile and ribbon width.

\begin{figure}[!htbp]
\centering
\includegraphics[width=\columnwidth]{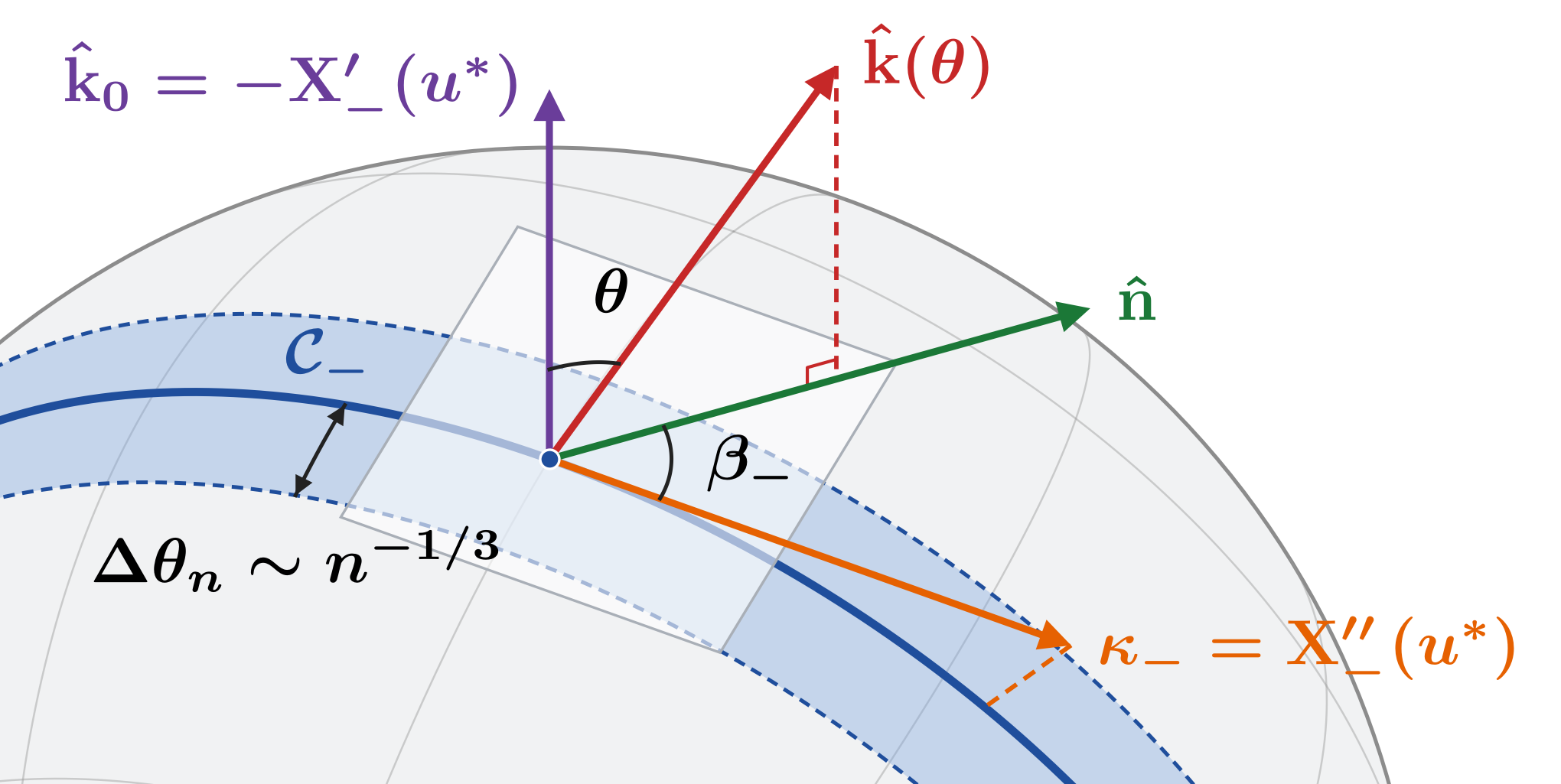}
\caption{Local geometry of a single mover radiation ribbon on the Kibble–Turok sphere. The solid blue curve denotes the ribbon centerline, \(\mathcal C_-=\{-\mathbf X_-'(u)\}\), surrounded by a shaded blue ribbon. The characteristic angular half width scales as \(\Delta\theta_n\sim n^{-1/3}\). At \(u=u^*\), the purple vector indicates the central radiation direction, \(\hat{\mathbf k}_0=-\mathbf X_-'(u^*)\). The red vector denotes the observation direction, \(\hat{\mathbf k}(\theta)\), displaced by an angle \(\theta\). The green vector \(\hat{\mathbf n}\), perpendicular to \(\hat{\mathbf k}_0\), specifies the direction of this angular displacement. The orange vector denotes the mover curvature, \(\boldsymbol\kappa_-=\mathbf X_-''(u^*)\), and \(\beta_-\) is the azimuthal angle between \(\hat{\mathbf n}\) and \(\boldsymbol\kappa_-\). The gray plane illustrates the local tangent plane at \(\hat{\mathbf k}_0\).}
\label{fig:singlemovergeometry}
\end{figure}

Following the work of \cite{Damour2001, Suresh2024}, we examine the behavior of a single mover's contribution at an angle, $\theta$, off the central direction of gravitational radiation propagation, $\hat{\mathbf{k}}_0\equiv -\mathbf{X}_-'(\sigma_-^*)$, by writing  it as $\hat{\mathbf{k}}(\theta) = \cos\theta \hat{\mathbf{k}}_0 + \sin\theta \hat{\mathbf{n}}$, where $\hat{\mathbf{n}} \perp \hat{\mathbf{k}}_0$. This configuration is shown in Fig.~\ref{fig:singlemovergeometry}.

Let $\hat{\mathbf{n}}$ have azimuth, $\beta_-$, measured from $\boldsymbol\kappa_- \equiv \mathbf{X}_-''(\sigma_-^*)$, so that
\begin{equation}\label{eq:azimuthdef}
    \hat{\mathbf{n}} \cdot \boldsymbol\kappa_- = \kappa_-\cos\beta_-, \qquad \kappa_- \equiv |\boldsymbol\kappa_-|.
\end{equation}
The vector $\boldsymbol\kappa_-$ is the curvature of the left-mover tangent curve at the cusp, and it is the same quantity that appears in the phase expansion: comparing with \eqref{eq:localcubiccoeffs},
\begin{equation}\label{eq:c3kappa}
    c_3 = |\mathbf{X}_-''(\sigma_-^*)|^2 = |\boldsymbol\kappa_-|^2 = \kappa_-^2,
\end{equation}
so the cubic coefficient in \eqref{eq:localcubiccoeffs} may be written $c_3/6 = \kappa_-^2/6$ from here on.

Recalling the phase definition in \eqref{eq:moverint}, $\Phi_-(\sigma_-) = \sigma_- + \hat{\mathbf{k}}\cdot\mathbf{X}_-(\sigma_-)$, we substitute the angularly displaced observation direction $\hat{\mathbf{k}}(\theta)$:

\begin{equation}
\Phi_-(\sigma_-;\theta) = \sigma_- + \left[\cos\theta\,\hat{\mathbf{k}}_0 + \sin\theta\,\hat{\mathbf{n}}\right]\cdot\mathbf{X}_-(\sigma_-).
\end{equation}

On axis ($\theta=0$), the stationary-point condition $\Phi_-'(\sigma_-^*)=0$ ensures that the linear terms in the previously defined local coordinate $\delta=\sigma_--\sigma_-^*$ cancel, leaving the cubic term as the leading contribution to the phase. Moving off axis breaks this cancellation and introduces a linear term proportional to $\theta^2\delta$. Since the angular width of the ribbon scales as $\theta\sim n^{-1/3}$, as derived below, we must retain the quadratic term in the expansion of $\cos\theta$. This term contributes to the angular detuning of the stationary point and is necessary to determine the finite width of the ribbon.

Keeping this term, we obtain
\begin{equation}
    \Phi_-(\sigma_-;\theta) = \sigma_- + \left(1-\frac{\theta^2}{2}\right)\hat{\mathbf{k}}_0 \cdot \mathbf{X}_-(\sigma_-)+\theta\hat{\mathbf{n}} \cdot \mathbf{X}_-(\sigma_-) + \mathcal{O}(\theta^3).
\end{equation}
An equivalent tilt is set up in \cite{Damour2001} directly on the null cone: writing $\ell^\mu = \hat{k}^\mu + d^\mu$ with $|\mathbf{d}|\simeq\theta$ and $\beta$ the angle between $\mathbf{d}$ and $\ddot{X}_-$, their Eq.~(3.17) is the four-dimensional analogue of the expansion above.

Using \eqref{eq:localcubiccoeffs}, we Taylor expand the phase $\Phi_-(\sigma_-;\theta)$ about $\sigma_-^*$ and make the substitution $\delta = \sigma_--\sigma_-^*$. The on-axis piece is retained through the first nonzero cubic term, with the $\theta^2/2$ correction carried through explicitly:
\begin{equation}\label{eq:onbeamtaylor}
    \left(1-\frac{\theta^2}{2}\right)\hat{\mathbf{k}}_0\cdot\vec x_-(\sigma_-^*+\delta) = \text{const} - \delta + \frac{\theta^2}{2}\delta + \frac{\kappa_-^2}{6}\delta^3 + \mathcal{O}(\delta^4).
\end{equation}

For the off-tilt phase, we expand $\hat{\mathbf{n}} \cdot \mathbf{X}_-(\sigma_-)$ about $\sigma_-^*$. The linear term terminates as $\hat{\mathbf{n}} \cdot\mathbf{X}_-'(\sigma_-)=0$, and the first leading non-zero term is quadratic:
\begin{equation}\label{eq:tiltedtaylor}
    \theta\hat{\mathbf{n}} \cdot \mathbf{X}_-(\sigma_-) = \theta \left[\text{const} + \frac{1}{2}\kappa_-\cos\beta_-\,\delta^2 + \mathcal{O}(\delta^3) \right],
\end{equation}
where we used $\hat{\mathbf{n}} \cdot \mathbf{X}_-'(\sigma_-^*)=0$ and $\hat{\mathbf{n}} \cdot \mathbf{X}_-''(\sigma_-^*)=\kappa_-\cos\beta_-$. Adding the linear-in-$\delta$ contribution $\delta$ from the bare $\sigma_-$ term in $\Phi_-(\sigma_-;\theta)=\sigma_-+\hat{\mathbf{k}}(\theta)\cdot\mathbf{X}_-(\sigma_-)$ cancels the residual $-\delta$ in \eqref{eq:onbeamtaylor}. Combining this with \eqref{eq:tiltedtaylor} gives the full phase expansion,
\begin{equation}\label{eq:beamexpansion}
\Phi_-(\delta;\theta) = \Phi_{0-}(\theta) + \frac{\theta^2}{2}\delta + \frac{\theta\kappa_-\cos\beta_-}{2}\delta^2 + \frac{\kappa_-^2}{6}\delta^3.
\end{equation}

To determine which terms contribute at high harmonics we consider the region where $\delta,\theta\sim n^{-1/3}$. In this region, each of the three terms scales as $n^{-1}$: $\theta^2\delta\sim n^{-1}$, $\theta\delta^2\sim n^{-1}$, and $\delta^3\sim n^{-1}$. Multiplication by the harmonic number $n$ therefore makes all three contributions of order unity in the phase of the mover integral, $\Phi_-$. Consequently, all three terms must be retained to describe the angular dependence of the radiation ribbon.

We now shift the cubic into its depressed form by substituting $\delta = s - \theta\cos\beta_-/\kappa_-$, which removes the $\delta^2$ term and leaves
\begin{equation}\label{eq:completedcube}
    \Phi_- = \tilde{\Phi}_{0-}(\theta,\beta_-) + \frac{\kappa_-^2}{6}s^3 + \frac{\theta^2\sin^2\!\beta_-}{2}\,s.
\end{equation}
Here, $\tilde{\Phi}_{0-}$ contains the terms independent of $s$ after the shift, which contribute only an overall phase factor to the mover integral and do not affect its amplitude. The shift also combines the terms proportional to $\cos^2\beta_-$, leaving a linear coefficient proportional to $\sin^2\beta_-$. This coefficient vanishes at $\beta_-=0$, along the curvature direction, $\boldsymbol\kappa_-$, and is maximal in the transverse direction.

The cubic phase expansion is consistent with that of Damour and Vilenkin \cite{Damour2001}. However, their approximation neglects the azimuth dependent quadratic term, resulting in an isotropic angular cutoff about the cusp direction. As discussed by Auclair, Gharib, and Steer \cite{Auclair2026} in their Appendix C, retaining this term reveals the ribbon geometry of the individual mover contributions. Completing the cubic gives the explicit $\sin^2\beta_-$ dependence of the linear coefficient and allows us to describe the transverse radiation profile in terms of the Airy function.

Now we can force the phase to match the form needed to evaluate the Airy integral from Eq.~\eqref{eq:airyfunction}. Writing \eqref{eq:foldint} in terms of the expanded phase from \eqref{eq:completedcube} yields,
\begin{equation}\label{eq:phaseexpairy}
    I_-^{\mu} \propto \mathbf{X}_-'(\sigma_-^*)e^{-in \Phi_{0-}} \int e^{-in \left[ \frac{\kappa_-^2}{6}s^3 + \frac{1}{2}\theta^2 \sin^2 \beta_- s \right]} ds.
\end{equation}
We can rescale the equation to remove the $\kappa_-^2$ coefficient on the cubic term. Setting $n\frac{\kappa_-^2}{6}s^3 = \frac{w^3}{3}$ and substituting $s=\rho w$ fixes the scaling constant:
\begin{equation}
    n\frac{\kappa_-^2}{6}\rho^3w^3 = \frac{w^3}{3} \rightarrow \rho = \left( \frac{2}{n \kappa_-^2} \right)^{\frac{1}{3}}.
\end{equation}
Therefore
\begin{equation}
    s = \left( \frac{2}{n\kappa_-^2} \right)^{\frac{1}{3}} w \rightarrow ds = \left ( \frac{2}{n\kappa_-^2} \right)^{\frac{1}{3}}dw.
\end{equation}

Plugging $s$ into \eqref{eq:phaseexpairy} returns the structure of the Airy integral \eqref{eq:airyfunction},
\begin{subequations}
\begin{align}
    \mathcal{I}_- &\;\propto\; \left(\frac{2}{n\kappa_-^2}\right)^{1/3} \int_{-\infty}^{\infty} e^{i(\frac{w^3}{3} + z_- w)}\,dw \\
      &= 2\pi\left(\frac{2}{n\kappa_-^2}\right)^{1/3}\mathrm{Ai}(z_-), \label{eq:tiltedairy}\\
    z_- &= \frac{1}{2^{2/3}}\left(\frac{n}{\kappa_-}\right)^{2/3} \theta^2\sin^2\!\beta_- \;\geq\; 0. \label{eq:airyarg}
\end{align}
\end{subequations}
Here $z_-$ measures the dimensionless angular displacement from the mover ribbon centerline. Equation~\eqref{eq:tiltedairy} is the \emph{scalar phase integral}, with the slowly varying vector prefactor suppressed; it is not by itself the complete radiative amplitude. To obtain $I_-^{\perp}$, the tangent prefactor in Eq.~\eqref{eq:moverint} must also be expanded and projected transverse to $\hat{\mathbf{k}}$. The leading projected terms contain both $\mathrm{Ai}(z_-)$ and $\mathrm{Ai}'(z_-)$, and scale as $n^{-2/3}$ when $\theta\sim n^{-1/3}$. The Airy argument controls their common transverse localization, while the vector prefactors determine the physical amplitude and polarization. This distinction is also retained by the $F$ and $G$ functions derived below from Burden's Bessel representation.

\begin{figure*}[!t]
    \centering
    \begin{minipage}[t]{0.48\textwidth}
        \centering
        \includegraphics[width=\linewidth]{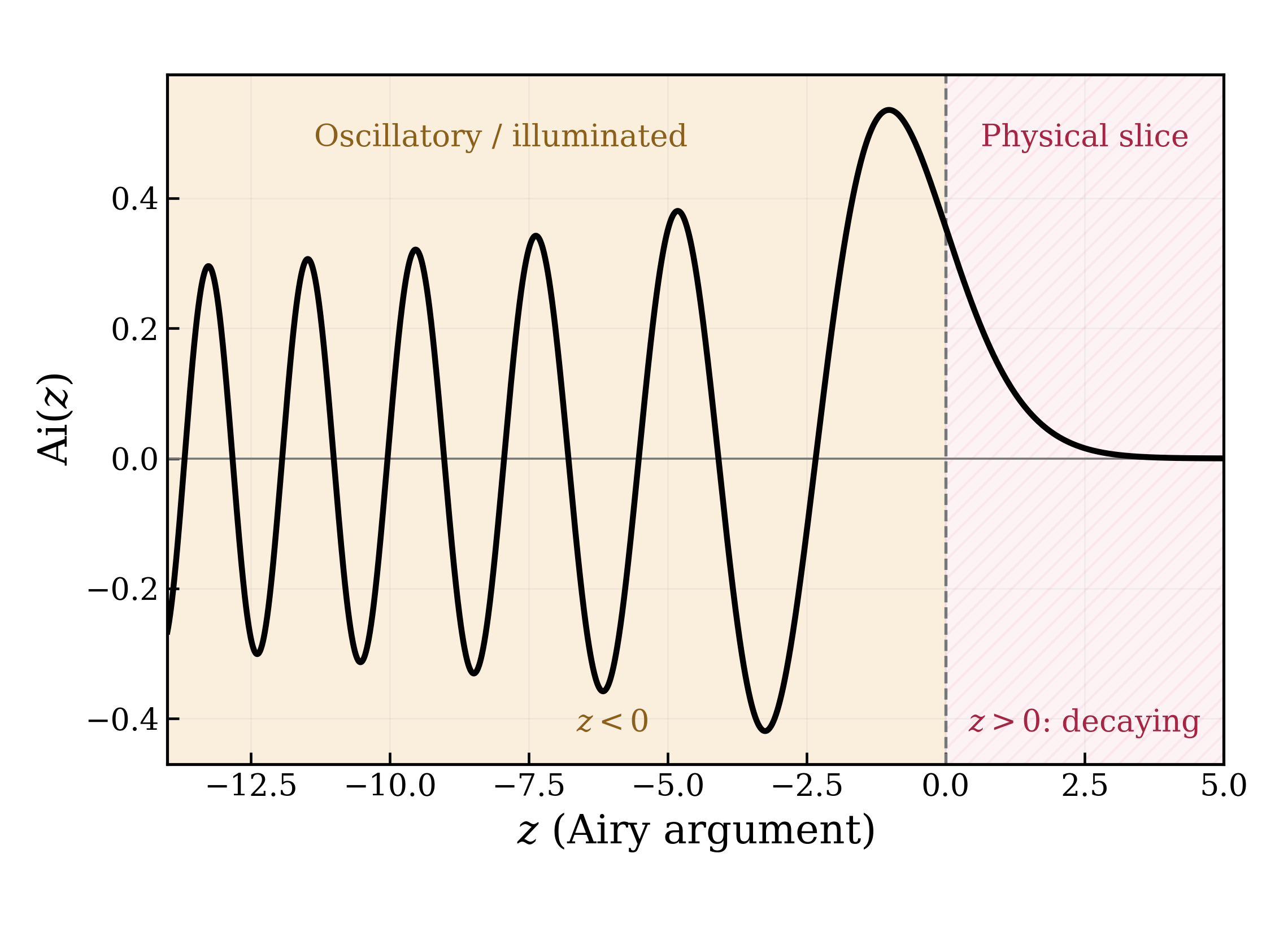}
    \end{minipage}
    \hfill
    \begin{minipage}[t]{0.48\textwidth}
        \centering
        \includegraphics[width=\linewidth]{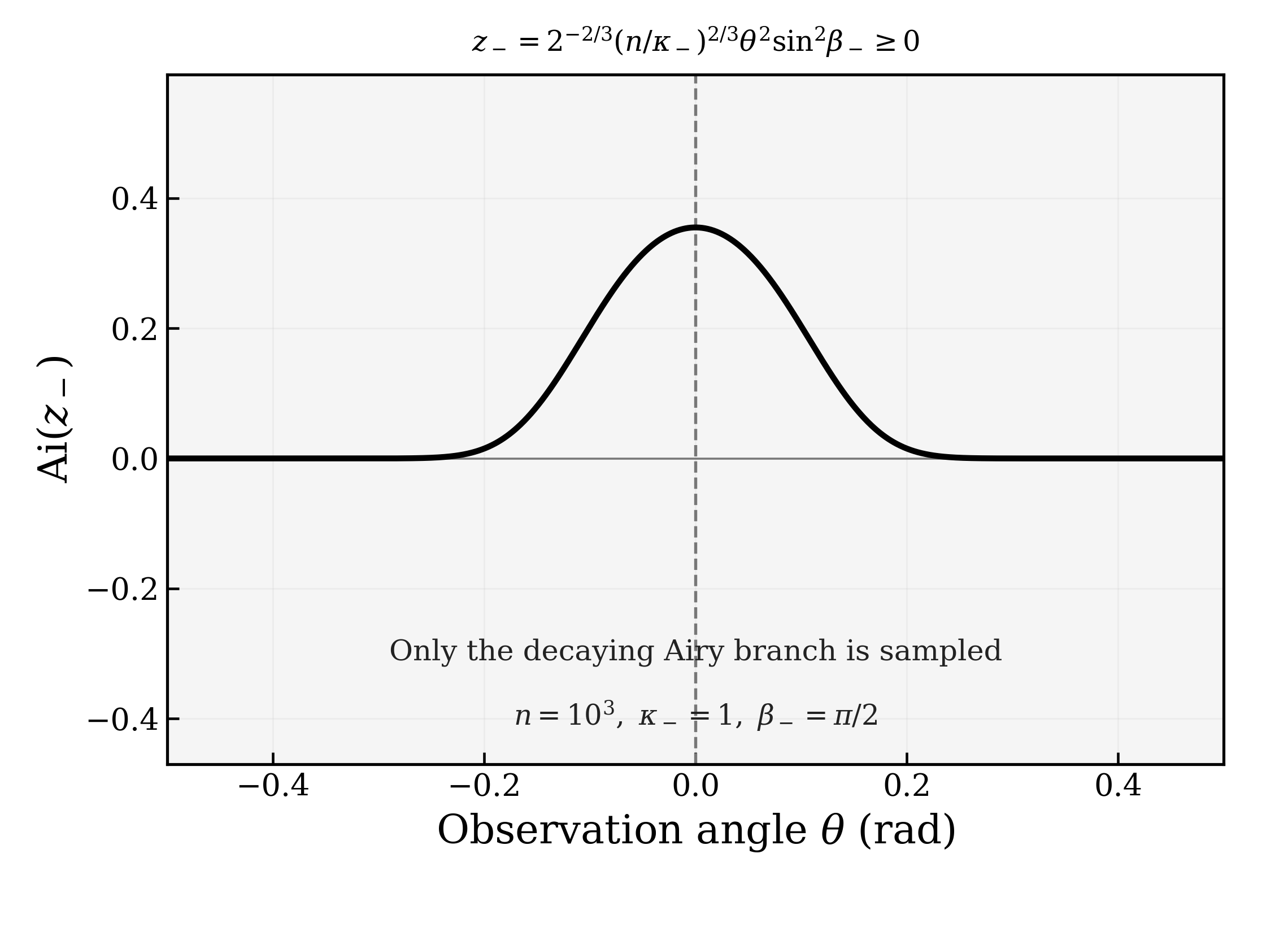}
    \end{minipage}
    \caption{
    Comparison of the full Airy function and the Airy
    profile of a single cosmic string mover.
    Left: The Airy function $\mathrm{Ai}(z)$ exhibits
    oscillatory behavior for $z<0$ and exponential
    decay for $z>0$.
    Right: The single-mover profile $\mathrm{Ai}(z_-)$
    from Eqs.~\eqref{eq:tiltedairy}--\eqref{eq:airyarg},
    for which $z_-\geq0$.
    Only the decaying branch is physically realized
    as the observation direction moves transversely
    away from the mover centerline.
    The characteristic angular width is given by
    Eq.~\eqref{eq:beamwidth}.
}
    \label{fig:tiltedairycomparison}
\end{figure*}

Since $z_-\geq 0$ for all observation angles, $\mathrm{Ai}(z_-)$ remains on its exponentially decaying branch rather than exhibiting oscillations. As the observation direction moves transversely away from the mover ribbon centerline, $z_-$ increases and the scalar Airy factor decreases monotonically; the full transverse radiation amplitude also contains $\mathrm{Ai}'(z_-)$. For $z_-\gtrsim 1$, this suppression follows the asymptotic behavior \(\mathrm{Ai}(z_-)\sim e^{-\frac{2}{3}z_-^{3/2}}\), as shown in Fig.~\ref{fig:tiltedairycomparison}.

The width of a mover ribbon is determined by the onset of exponential suppression, which occurs when $z_-\sim 1$. Using the expression for $z_-$ from Eq.~\eqref{eq:airyarg}, we obtain
\begin{equation}\label{eq:beamwidth}
\delta \sim (n\kappa_-^2)^{-1/3}, \qquad \theta\,|\sin\beta_-| \lesssim \left(\frac{2\kappa_-}{n}\right)^{1/3}.
\end{equation}
The angular width therefore scales with $n^{-1/3}$, and its magnitude is determined by the local mover curvature $\kappa_-$. An identical construction for the right mover, with $\boldsymbol\kappa_+\equiv\mathbf{X}_+''(\sigma_+^*)$, $\kappa_+\equiv|\boldsymbol\kappa_+|$, and azimuth $\beta_+$ measured from $\boldsymbol\kappa_+$, gives $z_+$ and $\theta_+$ following the same steps up to the sign convention in Eq.~\eqref{eq:moverint}.

This agrees with the beam-opening angle derived by \cite{Damour2001} in their Eq.~(3.22), $\theta_m\sim(2/(\ell|f|))^{1/3}$, which exhibits the same $n^{-1/3}$ scaling. Here, $\ell=L$ is the loop length and $|f|$ is the wave frequency. Their analysis considers transverse intersections of the two mover ribbons, where the characteristic width of the resulting radiation beam is comprised of the widths of the individual ribbons. A direct comparison of the numerical coefficients requires accounting for the different worldsheet parameterizations, since our coordinate $\sigma_-$ is dimensionless while theirs is dimensionful, introducing a factor of $L/2\pi$ in the curvature normalization.

Additionally, \cite{Damour2001} models the beam edge with a Heaviside step function, $\Theta[\theta_m-\theta]$ (their Eq.~(3.23)), obtained by comparing the leading terms rather than evaluating the full Airy integral. Our method retains the full Airy profile and its angular dependence through $\sin^2\beta_-$. On axis ($\theta=0$), the scalar integral scales as $n^{-1/3}$, while the physical transverse mover amplitude scales as $n^{-2/3}$, consistent with the stationary phase calculation of \cite{Damour2001}.

This confirms that the support of $|I_-^{\perp}|^2$ is anisotropic: it is a narrow ribbon of angular width $\sim n^{-1/3}$ around the tangent-image curve $\mathcal{C}_- \equiv \{-\mathbf{X}_-'(\sigma_-)\}$, falling off only transverse to $\mathcal{C}_-$, where by \eqref{eq:phase1std} every point of $\mathcal{C}_-$ ($\beta_-=0$) is itself a degenerate stationary point. A single mover's contribution is therefore not isotropic in $\theta$ about $\hat{\mathbf{k}}_0$; the shape amplitude of $dP_n/d\Omega$ depends on the two mover ribbons' overlap.

It is important to note that these mover ribbons are not yet the radiation pattern. By \eqref{eq:poweranglemp},
$dP_n/d\Omega$ scales with the \emph{product} of the squares of the magnitudes of the two mover integrals, $|I_-^{\perp}|^2|I_+^{\perp}|^2$. The
emission therefore lives not on either ribbon but on their intersections: writing
$\mathcal{C}_+\equiv\{\mathbf{X}_+'(\sigma_+)\}$ for the right-mover ribbon centreline,
the directions common to $\mathcal{C}_-$ and $\mathcal{C}_+$ are exactly those
satisfying $\mathbf{X}_-'(\sigma_-^*)=-\mathbf{X}_+'(\sigma_+^*)$, the cusp condition. A beam
is the crossing of two ribbons. The question of the effects of how these two ribbons are arranged relative to one
another, how many times they cross, at what angle, and what happens when they
cease to cross transversely.

We see this same scaling behavior in \cite{Vachaspati1985} which calculated the high-$n$ behavior of $dP_n/d\Omega$ with Bessel function asymptotics rather than a stationary-phase expansion, and described the beam edge with a step function much like \cite{Damour2001}. Their amplitude scales as $J_n'(na)\sim0.41\,n^{-2/3}$ at the turning point $a=1$ (their on-axis case, $\theta=0$); this coefficient is the Debye asymptotic expansion of a large-order Bessel function near its turning point, whose closed form, $2^{2/3}/(3^{1/3}\Gamma(1/3))\approx0.4098$, is built from the same normalization constants that fix $\mathrm{Ai}(0)$ \cite{Olver1974}. Their beam-width scaling shows the same $n^{-1/3}$ falloff found here and in \cite{Damour2001}. This is a useful cross-check precisely because the two methods share no obvious machinery: one begins from Fourier analysis of the loop's motion, the other from a local cubic expansion about a stationary point in the phase, yet both land on the same exponent and leading coefficient (up to normalization).

What neither \cite{Vachaspati1985} nor \cite{Damour2001} provide, however, is a single closed-form expression valid across the full angular profile. Vachaspati-Vilenkin assembles their result from two separately matched asymptotic regimes: a power law for $n\ll n_*$; and an exponential falloff $\exp(-n/n_*)$ for $n\gg n_*$ glued together at the crossover. While \cite{Damour2001} use a step function in $\theta$ to the same end. Equation~\eqref{eq:tiltedairy} supplies a uniform local Airy factor across the angular transition, while the physical transverse amplitude requires the accompanying derivative and projection terms. This retains the smooth suppression beyond the characteristic ribbon width without imposing a sharp cutoff. It is also not an on-axis approximation: the $\sin^2\beta_-$ dependence shows explicitly how the ribbon narrows as the observer's tilt direction sweeps away from the curvature vector $\boldsymbol\kappa_-$, a dependence invisible to a treatment fixed at $\theta=0$.

It is worth stressing the scope of this comparison, however. The calculation from \cite{Vachaspati1985} holds only for the $\alpha=0$ trajectory \eqref{eq:VVzerotraj}: their Bessel asymptotics rely on the fully circular mover paths of that case, and neither the constant $0.41$ nor the scaling $n_*\sim3|\sin\theta\sin(\phi/2)|^{-3}$ retain an equivalent closed form once $\alpha\neq0$ introduces additional cusps and inter-cusp interactions. This approximation also fails in the extreme-angle limit $\phi\to0,\pi$, where the beaming becomes continuous and gives the $P_n\sim n^{-1}$ coincident-ribbon limit of Sec.~\ref{sec:coincidentband}. 

Our local single-mover construction, by contrast, follows from the expansion of the phase above with the Virasoro constraints, and depends only on the generic stationary-point condition $\mathbf{X}_-'(\sigma_-^*)=-\hat{\mathbf{k}}$, rather than on the special circular form of the $\alpha=0$ trajectories. Extending the full two-mover radiation analysis to $\alpha\neq0$, where multiple stationary and nearly stationary regions can contribute, is left to future work.

\subsection{Two-Ribbon Geometry and Exact Coincident-Ribbon Limits}

\begin{figure*}[t]
\centering
\includegraphics[width=\textwidth]{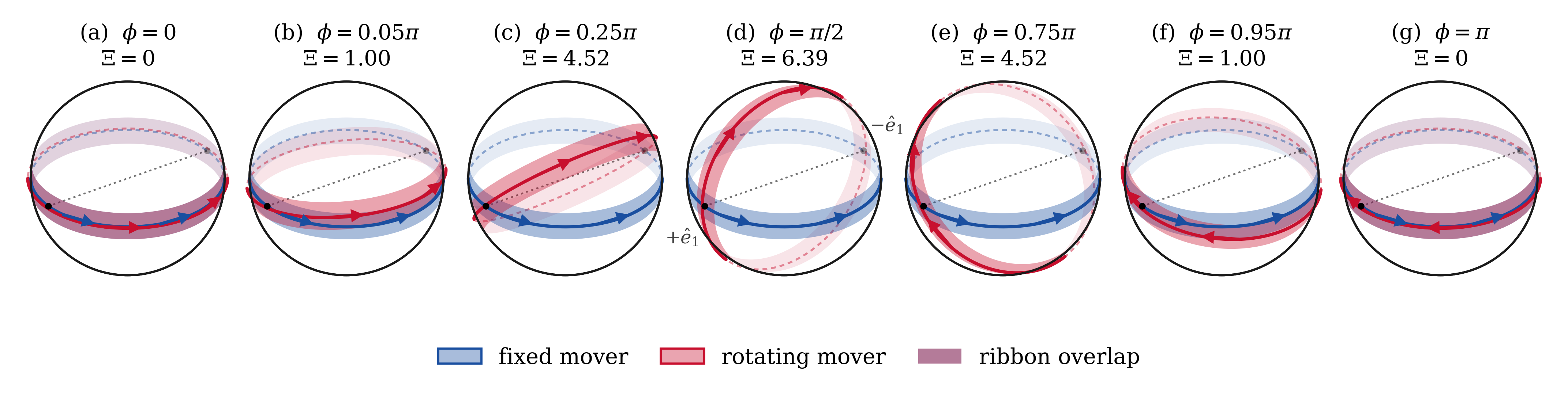}
\caption{Mover-ribbon geometry across the $\alpha=0$ family at $n=261$. The centerline, $C_-$, is fixed in blue while $C_+$ rotates with $\phi$ in red, and the arrows indicate the relative mover orientation. Both ribbons have angular width $\sim n^{-1/3}$. The separation parameter $\Xi=n^{1/3}|\sin\phi|$ distinguishes the Coincident-Ribbon regime ($\Xi\lesssim1$) from the resolved, transverse-crossing cusp regime ($\Xi\gg1$).}
\label{fig:bandoverlap}
\end{figure*}
The ribbon width result of the previous section is for a single mover, either
$\mathbf{X}_-'$ or $\mathbf{X}_+'$. A cusp occurs where the two mover ribbons
intersect. The cusp condition $\mathbf{X}_-'(\sigma_-^*)=-\mathbf{X}_+'(\sigma_+^*)$, not the
Virasoro constraint, $|\mathbf{X}_-'|=|\mathbf{X}_+'|=1$ (which holds
identically, everywhere on the loop), is what picks out the intersections where a cusp forms.
Ref. \cite{Damour2001} investigates the case
where the mover ribbons have two transverse crossings on the Kibble-Turok sphere but does not
investigate the case where the mover ribbons themselves coincide for an extended portion of their great circles. At extreme $\phi$ angles, the mover ribbons overlap as $\phi$ describes the relative angle between the mover great circles, $\mathcal{C}_-$ and $\mathcal{C}_+$. In this section, we use the framework from the previous section to describe the ribbon crossover regions which depend on $n$ and $\phi$; both analytically and numerically. We primarily follow the work of \cite{Burden1985}, which extends the work of \cite{Vachaspati1985}, and derive the brightness and angular profile of the emitted ribbon of gravitational radiation using the Airy function.

The difference in the power spectra between generic cusps and the coincident-ribbon regime arises from the geometry of the overlapping mover ribbons. In both regimes, Eqs.~\eqref{eq:burden} and \eqref{eq:fandg} give the same characteristic angular power near the center of the ribbons,
\begin{equation}
\frac{dP_n}{d\Omega} \sim n^2\left(n^{-4/3}\right)^2 = n^{-2/3}.
\end{equation}
Thus, the local radiated power per unit solid angle has the same $n^{-2/3}$ scaling in both regimes. The difference in the total power spectra, $P_n$, comes from the angular area over which the two mover ribbons overlap. For generic cusps, this overlap is localized near the intersections of the ribbons, whereas in the coincident-ribbon regime, it extends longitudinally along the nearly coincident centerlines.

For generic cusps, the two mover ribbons intersect transversely. Each has angular width $\Delta\theta\sim n^{-1/3}$, as found in Sec.~\ref{sec:beamwidth}, so their overlap occupies the full angle
\begin{equation}\label{eq:localized}
    \Delta\Omega_{\rm cusp}\sim n^{-2/3}.
\end{equation}
Integrating over this region effectively combines the powers from the brightness and angular resolution,
\begin{equation}\label{eq:cusppower}
    P_n^{\rm cusp}
    \sim n^{-2/3}\Delta\Omega_{\rm cusp}
    \sim n^{-4/3}.
\end{equation}

When the mover ribbons overlap, the overlap extends along a great circle rather than being localized at a single intersection on the Kibble--Turok sphere as shown in Fig.~\ref{fig:bandoverlap}. The longitudinal component contributes $O(1)$, while the transverse width remains $n^{-1/3}$, giving
\begin{equation}\label{eq:transwidth}
    \Delta\Omega_{\rm coincident}\sim n^{-1/3}.
\end{equation}
Consequently,
\begin{equation}\label{eq:n1scaling}
    P_n^{\rm coincident}
    \sim n^{-2/3}\Delta\Omega_{\rm coincident}
    \sim n^{-1}.
\end{equation}

A generic cusp is localized in two angular directions, and in the coincident-ribbon limit the emission remains localized in only one direction and extends over an $O(1)$ arc in the other. The Airy scaling of the local radiation brightness of \eqref{eq:localized} is unchanged.

We begin with the trajectory
equation for $\alpha = 0$ from Eq.~\eqref{eq:VVzerotraj}, which has two movers on great
circles on the Kibble--Turok sphere,
\begin{equation}
\begin{split}
    \mathbf{X}_-'(\sigma_-) &= (\cos \sigma_-, \sin \sigma_-, 0), \\
    \mathbf{X}_+'(\sigma_+) &= (\cos \sigma_+, \cos \phi \sin \sigma_+, \sin \phi \sin \sigma_+).
\end{split}
\label{eq:a0movers}
\end{equation}

The two mover curves lie in separate planes, whose orientations are determined by the normal vectors
\begin{equation}\label{eq:axes}
\begin{aligned}
\hat{\mathbf{n}}_- &= \hat{\mathbf{e}}_3, \\
\hat{\mathbf{n}}_+ &= (0,-\sin\phi,\cos\phi).
\end{aligned}
\end{equation}
Their dot product, $\hat{\mathbf{n}}_-\cdot\hat{\mathbf{n}}_+=\cos\phi$, shows that $\phi$ determines the relative orientation of the two mover planes.

Cusps occur where the mover tangents satisfy $\mathbf{X}_-'(\sigma_-^*)=-\mathbf{X}_+'(\sigma_+^*)$. Since the left mover lies entirely in the $(\hat{\mathbf{e}}_1,\hat{\mathbf{e}}_2)$ plane, its third component vanishes. The third component of the right mover must therefore also vanish, requiring $\sin\phi\sin \sigma_+^*=0$. For $0<\phi<\pi$, this gives $\sigma_+^*=0$ or $\pi$, corresponding to the two isolated cusp intersections. At the endpoints $\phi=0,\pi$, the two mover planes coincide, and the cusp condition can instead be satisfied continuously along the mover curves.

The degree of ribbon separation/overlap depends on both the loop
geometry and the harmonic number $n$. For a point $\mathbf{X}_-'(\sigma_-)$ on the
first mover great circle, its perpendicular angular distance from the
second great circle is
\begin{equation}
    d(\sigma_-)
    = \arcsin\left|
        \mathbf{X}_-'(\sigma_-)\cdot\hat{\mathbf{n}}_+
      \right|
    = \arcsin|\sin \sigma_-\,\sin\phi|.
\end{equation}
The two circles coincide at $\phi=0,\pi$, and their
separation away from these intersections is determined by $\sin\phi$.

Comparing the centerline separation with the single-mover ribbon width gives
\begin{equation}
\frac{d(\sigma_-)}{\Delta\theta}
\sim n^{1/3}|\sin \sigma_-\,\sin\phi|.
\end{equation}
The dependence on $n$ and $\phi$ therefore defines the dimensionless separation parameter
\begin{equation}\label{eq:Xi}
\boxed{\Xi\equiv n^{1/3}|\sin\phi|}.
\end{equation}
The parameter $\Xi$ measures the characteristic angular separation between the two mover centerlines in units of the individual ribbon width, $\Delta\theta\sim n^{-1/3}$, derived in Sec.~\ref{sec:beamwidth}. When $\Xi\ll1$, the ribbons are nearly coincident, while for $\Xi\gg1$, their overlap is localized near the two cusp intersections, as shown in Fig.~\ref{fig:bandoverlap}.

For $0<\phi<\pi$, the cusp condition $\mathbf{X}_-'(\sigma_-^*)=-\mathbf{X}_+'(\sigma_+^*)$ gives two solutions, $(\sigma_-^*,\sigma_+^*)=(\pi,0)$ and $(0,\pi)$. Using $\hat{\mathbf{k}}=-\mathbf{X}_-'(\sigma_-^*)$, these correspond to radiation directions $\hat{\mathbf{k}}=\pm\hat{\mathbf{e}}_1$. At the endpoints $\phi=0,\pi$, the mover great circles coincide, and the cusp condition is satisfied continuously along the curves rather than at two isolated intersections.

For the $\alpha = 0$ case, the two mover integrals \eqref{eq:moverint} reduce to Bessel functions, as described in \cite{Vachaspati1985, Burden1985}. We use Burden's exact $M=N=1$ expression, given in Eq.~\eqref{eq:burdenexpanded}, for this same trajectory family. For the turning-point analysis it is useful to rewrite that equation in direct-plus-interference form,
\begin{equation}
\frac{dP_n}{d\Omega}=8\pi n^2\Big[\Theta(\theta_-)\,\Theta(\theta_+) -4\cot\theta_-(J_nJ_n')_-\cot\theta_+\,(J_nJ_n')_+\Big],
\label{eq:burdenexpanded}
\end{equation}
where
\begin{equation}
\Theta(\theta_{\pm})\equiv\cot^2\!\theta_{\pm}\;J_n^2(n\sin\theta_{\pm})+J_n'^2(n\sin\theta_{\pm}).
\label{eq:Thetadef}
\end{equation}
Here, $\theta_-$ and $\theta_+$ are the angles between the observation direction, $\hat{\mathbf{k}}$, and the normal vectors $\hat{\mathbf{n}}_-$ and $\hat{\mathbf{n}}_+$ of the respective mover planes, defined by $\cos\theta_\pm=\hat{\mathbf{k}}\cdot\hat{\mathbf{n}}_\pm$. The radiation from each mover is concentrated near $\theta_\pm=\pi/2$, where the observation direction lies in the corresponding mover plane.

Equation~\eqref{eq:burdenexpanded} is algebraically equivalent to the manifestly positive form in Eq.~\eqref{eq:burden}; the decomposition is used here because it separates the direct and interference contributions that become the functions $F$ and $G$ below.

The Bessel factors in Eq.~\eqref{eq:burdenexpanded} are significant only near the turning
point where $\sin \theta \rightarrow 1$ and the Bessel function switches from oscillating to decaying. Taking the turning-point asymptotics
for this region from \cite{Olver1974}, in the form used already in
Section~\ref{sec:beamwidth}, we obtain
\begin{equation}
\begin{aligned}
J_n\big(n(1-w)\big)&\simeq\Big(\tfrac{2}{n}\Big)^{1/3}
   \mathrm{Ai}\big(2^{1/3}n^{2/3}w\big),\\
J_n'\big(n(1-w)\big)&\simeq-2^{2/3}n^{-2/3}\,
   \mathrm{Ai}'\big(2^{1/3}n^{2/3}w\big).
\end{aligned}
\label{eq:olver}
\end{equation}

To zoom in on the turning point, we substitute $x=n(1-\epsilon)$, which reduces the Bessel equation to the Airy equation near $\epsilon=0$. Here, $\epsilon=1-x/n$ measures the fractional deviation from the turning point, giving the Airy argument $\mathrm{Ai}(2^{1/3}n^{2/3}\epsilon)$. For $\epsilon>0$ the Airy function decays, while for $\epsilon<0$ it oscillates. The Bessel argument in Eq.~\eqref{eq:Thetadef} is $n\sin\theta$, so the turning point occurs at $\theta=\pi/2$, with $\epsilon=1-\sin\theta$.

Writing $w\equiv\cos\theta$ for the angular distance from the turning point,
\begin{equation} \label{eq:trigiden}
    \sin\theta = \sqrt{1-w^2} \approx 1-\frac{w^2}{2}, \qquad v \approx \frac{w^2}{2}.
\end{equation}
The deviation feeding the Airy reduction is therefore quadratic in $\cos\theta$, which means $v\ge0$ for all $\theta$: the argument never exceeds the order, so only the decaying branch is realized and the transition is symmetric about $\theta=\pi/2$. The Airy argument becomes $2^{1/3}n^{2/3}(w^2/2)=2^{-2/3}(n^{1/3}w)^2$, which is $O(1)$ only in the narrow window $w\sim n^{-1/3}$. 

We rescale the equation with a change of variables,
\begin{equation}
t \equiv n^{1/3}w = n^{1/3}\cos\theta,
\end{equation}
which holds $t=O(1)$ across the full region of the transition width and puts the Airy argument at $Ai(t^2/2^{2/3})$. 

Lastly, we need to write $\cot \theta$ near the turning point where $\sin \theta \rightarrow 1$ so $\cot \theta = \frac{\cos \theta}{\sin \theta} \approx \cos \theta = tn^{-1/3}$.
Now we write \eqref{eq:burdenexpanded} and \eqref{eq:Thetadef} at the turning point in terms of these transformed variables. 

Starting with \eqref{eq:Thetadef}, it is composed of two terms, and it will be useful to define $\xi = \frac{t^2}{2^{2/3}}$. The first is, 

\begin{equation}
\begin{aligned}
    \cot^2\theta J_n^2(n\sin\theta) = &(t n^{-1/3})^2 \left(\frac{2}{n} \right)^{2/3}Ai^2(\xi) \\
    = & 2^{2/3}t^2n^{-4/3}Ai^2(\xi),
\end{aligned}
\end{equation}
and the second term is
\begin{equation}
    J_n'^2(n\sin\theta) = (2^{2/3} n^{-2/3})^2 Ai'^2(\xi) = 2^{4/3}n^{-4/3}Ai'^2.
\end{equation}
Inserting these into \eqref{eq:Thetadef}, pulling out the common factor of $n^{-4/3}$, and defining the terms inside the parentheses as $F(t) \equiv 2^{2/3}t^2Ai^2(\xi) +2^{4/3}Ai'^2(\xi)$,

\begin{equation}
    \begin{aligned}
    \Theta(\theta) = & n^{-4/3} \left( 2^{2/3}t^2Ai^2(\xi) +2^{4/3}Ai'^2(\xi) \right) \\
    \equiv & n^{-4/3}F(t).
    \end{aligned}
\end{equation}
Similarly for the $\cot \theta_{\pm}(J_n J_n')_{\pm}$ piece,
\begin{equation}
\begin{aligned}
    \cot \theta_{\pm}(J_n J_n')_{\pm} = & t_{\pm}n^{-1/3} (\left(\frac{2}{n} \right)^{1/3}Ai(\xi))(-2^{2/3}n^{-2/3}Ai'(\xi)) \\
    = & -n^{-4/3}2tAi(\xi)Ai'(\xi).
\end{aligned}
\end{equation}
It is convenient to absorb the terms behind $n^{-4/3}$ such that $G(t) \equiv -2tAi(\xi)Ai'(\xi)$, and we write the $\cot$ term as
\begin{equation}
    \cot \theta_{\pm}(J_n J_n')_{\pm} = n^{-4/3}G(t).
\end{equation}

Therefore, gravitational power output from the cusp is built upon two equations:
\begin{equation}\label{eq:fandg}
    \begin{aligned}
        F(t) = & 2^{2/3}t^2Ai^2(\xi) +2^{4/3}Ai'^2(\xi) \\
        G(t)= & -2t Ai(\xi)Ai'(\xi).
    \end{aligned}
\end{equation}

To determine the brightness of the radiation, we examine the amplitudes of these functions. Defining
\begin{equation}
    A(t)\equiv 2^{1/3}t\,Ai(\xi), \qquad B(t)\equiv 2^{2/3}Ai'(\xi),
\end{equation}
we can rewrite $F$ and $G$ as
\begin{equation}
    F=A^2+B^2, \qquad G=-AB.
\end{equation}
Combining these expressions gives
\begin{equation}
    F(t)\mp2G(t)=[A(t)\pm B(t)]^2\geq0.
\end{equation}
This identity shows that the combinations $F\mp2G$ are perfect squares and therefore cannot be negative. The function $F$ contains the sum of the squared amplitudes, while $G$ describes their cross term. The $G$ term is a mixed contribution from the two mover amplitudes in Burden's angular power expression, not interference between radiation from distinct cusps. Depending on the relative signs of $A$ and $B$, this cross term can either increase or decrease the resulting amplitude. This distinction becomes important in the coincident-ribbon regime, where the relative orientation of the two movers determines whether their interference contributions enhance or suppress the radiated power.

Since the Airy argument, $\xi$, depends only on $t^2$: $F$ is even and
$G$ is odd,
\begin{equation} \label{eq:parity}
    F(-t)=F(t),
    \qquad
    G(-t)=-G(t).
\end{equation}
These parity properties are significant in the two regions where $\phi \rightarrow 0,\pi$ as they determine whether the ribbons' directions of motion are aligned or anti-aligned. 

For $\phi = 0$, the two mover ribbons are moving with the same orientation such that $t_+=t_-=t$ where $t_{\pm}= n^{1/3}\cos\theta_{\pm}$ which are the rescaled transverse coordinates of the two mover ribbons. In the Airy region near the center of the ribbon Eq.~\eqref{eq:burdenexpanded} reduces to 
\begin{align}
    P_n(\phi = 0)
    &= 8\pi n^2
       \int_0^{2\pi}d\chi
       \int_{-\infty}^{\infty}
       n^{-8/3}
       \left[F^2(t)-4G^2(t)\right]
       n^{-1/3}dt \\
    &= 16\pi^2 n^{-1}
       \int_{-\infty}^{\infty}
       \left[F^2(t)-4G^2(t)\right]dt.
\end{align}

We therefore define
\begin{equation}
    A_0\equiv
    \int_{-\infty}^{\infty}
    \left[F^2(t)-4G^2(t)\right]dt,
\end{equation}
so that
\begin{equation}\label{eq:Iminus}
    \boxed{P_n(0)\sim16\pi^2 A_0\,n^{-1}}.
\end{equation}

Numerically evaluating the integral gives $A_0=0.031690$, which determines the coefficient of the power spectrum at $\phi=0$:
\begin{equation}
    P_n(0)\simeq5.00430\,n^{-1}.
\end{equation}
This approach returns the $n^{-1}$ scaling in the Coincident-Ribbon Limit with a numerical coefficient setting the overall magnitude of the radiation emitted at each harmonic.

Similarly to $P_n(0)$, we calculate $P_n(\pi)$. For $\phi = \pi$ the movers are anti-aligned and move in opposite directions relative to one another such that $t_+=-t_-=-t$. Since $F(t)$ is even and $G(t)$ is odd, the direct contribution from $F(t)$ stays the same, but the interference piece, $G(t)$, flips signs. Effectively, the interference is destructive when the movers align at $\phi = 0$, and constructive when the movers are anti-aligned at $\phi =\pi$. 

Equation~\eqref{eq:burdenexpanded} then gives
\begin{align}
P_n(\pi)
&= 8\pi n^2
   \int_0^{2\pi}d\chi
   \int_{-\infty}^{\infty}dt \nonumber\\
&\quad \times n^{-8/3}n^{-1/3}
   \left[F^2(t)+4G^2(t)\right] \\
&= 16\pi^2 n^{-1}
   \int_{-\infty}^{\infty}dt\,
   \left[F^2(t)+4G^2(t)\right].
\end{align}
We then define
\begin{equation}
    A_\pi\equiv
    \int_{-\infty}^{\infty}
    \left[F^2(t)+4G^2(t)\right]dt,
\end{equation}
so that
\begin{equation}\label{eq:Iplus}
    \boxed{P_n(\pi)\sim16\pi^2 A_\pi\,n^{-1}}.
\end{equation}
Numerically, $A_\pi=0.146148$, giving
\begin{equation}
    P_n(\pi)\simeq23.07875\,n^{-1}.
\end{equation}

We can see that the overall scaling, $n^{-1}$ is the same between the two, but the coefficient, which determines the brightness, is different at the two extremes. Taking the ratio of powers,

\begin{equation}\label{eq:pnratio}
    \frac{P_n(\pi)}{P_n(0)}
    =\frac{A_\pi}{A_0}
    =4.6118.
\end{equation}
As such, the brightness when the movers are anti-aligned $(\phi=\pi)$, which corresponds to a cosmic string loop in the form of a rotating double ribbon or lighthouse, is approximately $4.6$ times brighter than the aligned mover case for $(\phi = 0)$, which corresponds to a collapsing and expanding circular cosmic string loop. 

\begin{figure*}[!t]
\centering
\includegraphics[width=\textwidth,height=0.75\textheight,keepaspectratio]{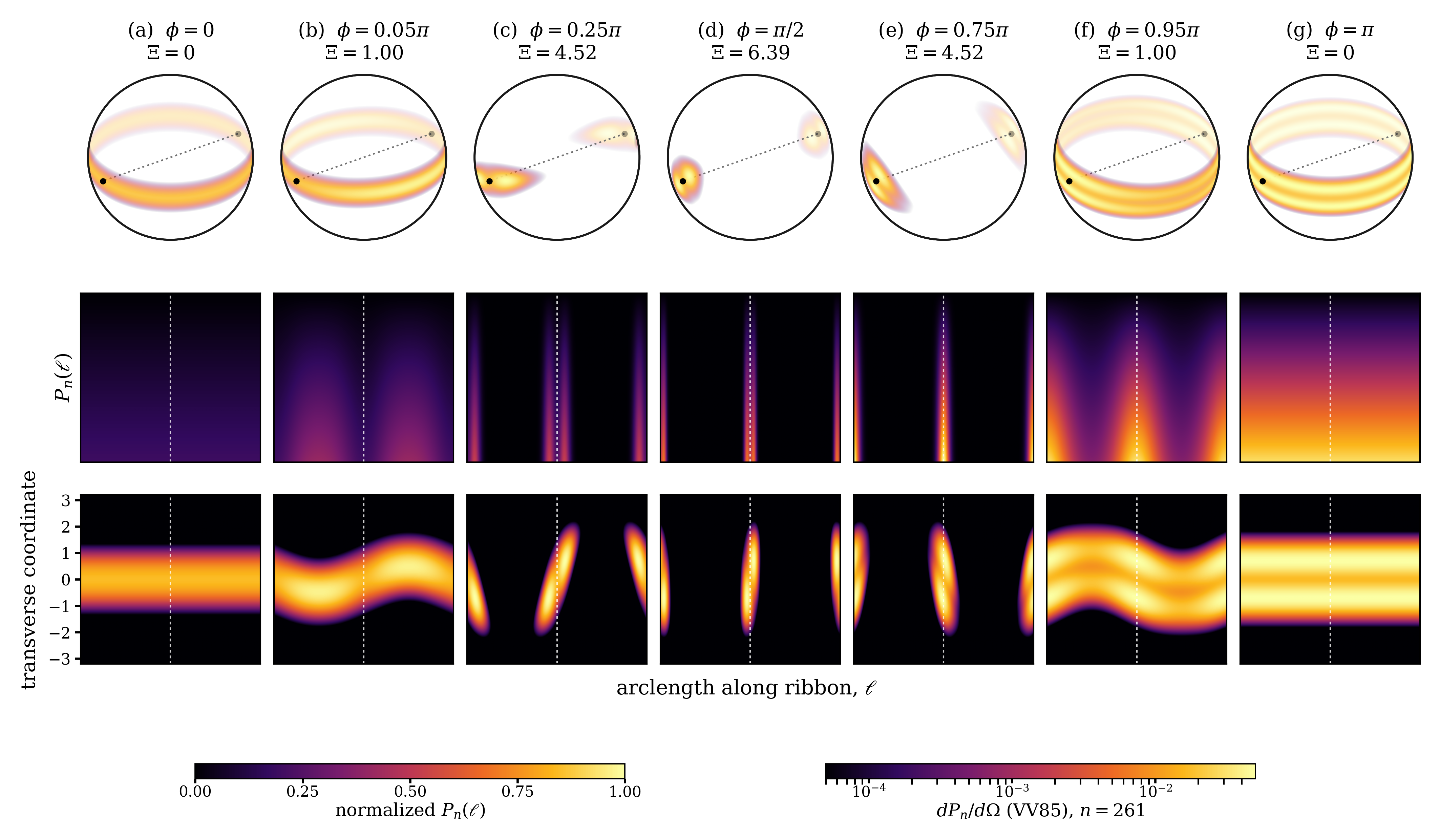}
\caption{Radiation patterns corresponding to the mover geometries of Fig.~\ref{fig:bandoverlap}, evaluated at $n=261$ from Burden's exact $M=N=1$ expression. Top: angular power $dP_n/d\Omega$ on the sky. Middle: transversely integrated power $P_n(\ell)$ along the mover ribbon. Bottom: resolved transverse structure of $dP_n/d\Omega$, where the two mover coordinates are $t_\pm=n^{1/3}\cos\theta_\pm$. Increasing $\Xi$ localizes the emission from an extended ring to the two cusp directions, while the difference between mirrored $\phi$ and $\pi-\phi$ configurations reflects the orientation-dependent interference term.}
\label{fig:ringlawradiation}
\end{figure*}

The brightness asymmetry stems from the
interference term: reversing the orientation of one ribbon leaves the even $F$ contribution unchanged while reversing the odd $G$
contribution, changing $F^2-4G^2$ into $F^2+4G^2$. So, it is a combination of $\Xi$ and the movers' alignment that determines the brightness of the outgoing gravitational radiation, as shown in Fig.~\ref{fig:ringlawradiation}.

The endpoints $\phi=0,\pi$ behave distinctly from the generic cusp geometries $0 < \phi <\pi$. For any fixed $0<\phi<\pi$, the scaling variable $\Xi=n^{1/3}|\sin\phi|$ grows without bound as $n\rightarrow\infty$ and sufficiently high harmonics will eventually resolve the two mover ribbons and recover the $n^{-4/3}$ scaling of a generic cusp. However, for $\phi=0,\pi$: $\Xi =0$ always; and there is no separation between the ribbons at any harmonic. The movers in these configurations are always coincident and either aligned or anti-aligned. For the endpoints, and for arbitrarily large $n$, the power scales with $n^{-1}$ and never crosses into the generic $n^{-4/3}$ regime.

\section{Universal Scaling Law}
\label{sec:scaling}

\begin{figure*}[htb]
\centering
\includegraphics[height=0.45\textheight,keepaspectratio]{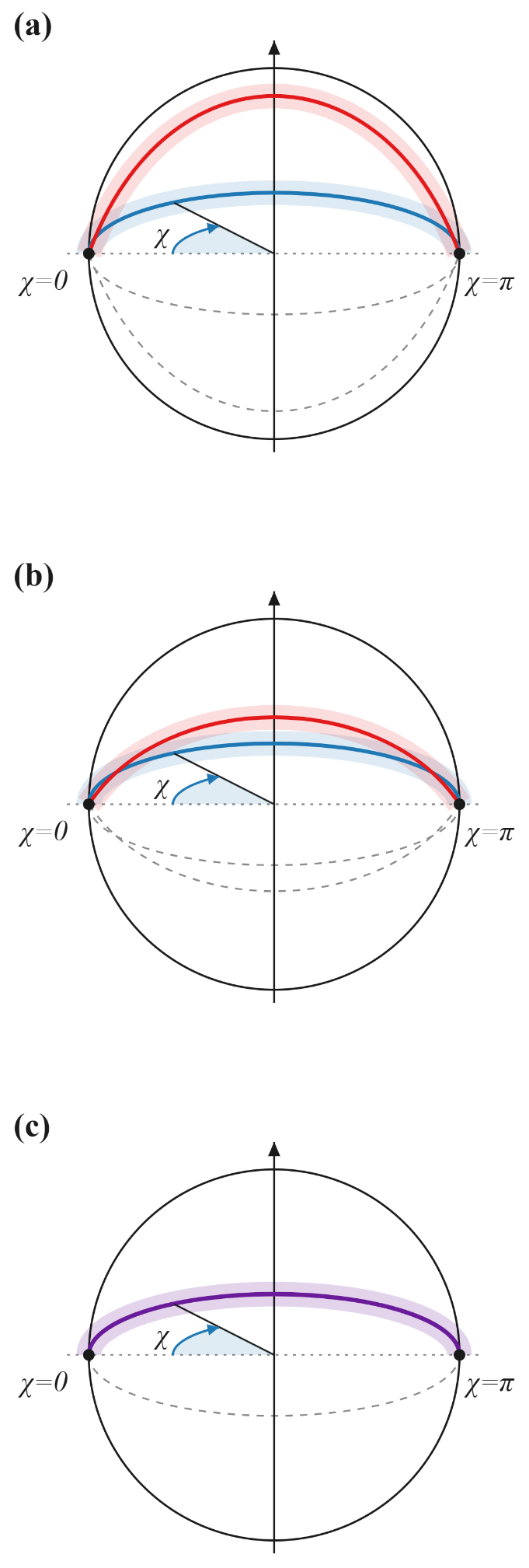}
\hspace{0.025\textwidth}
\includegraphics[height=0.45\textheight,keepaspectratio]{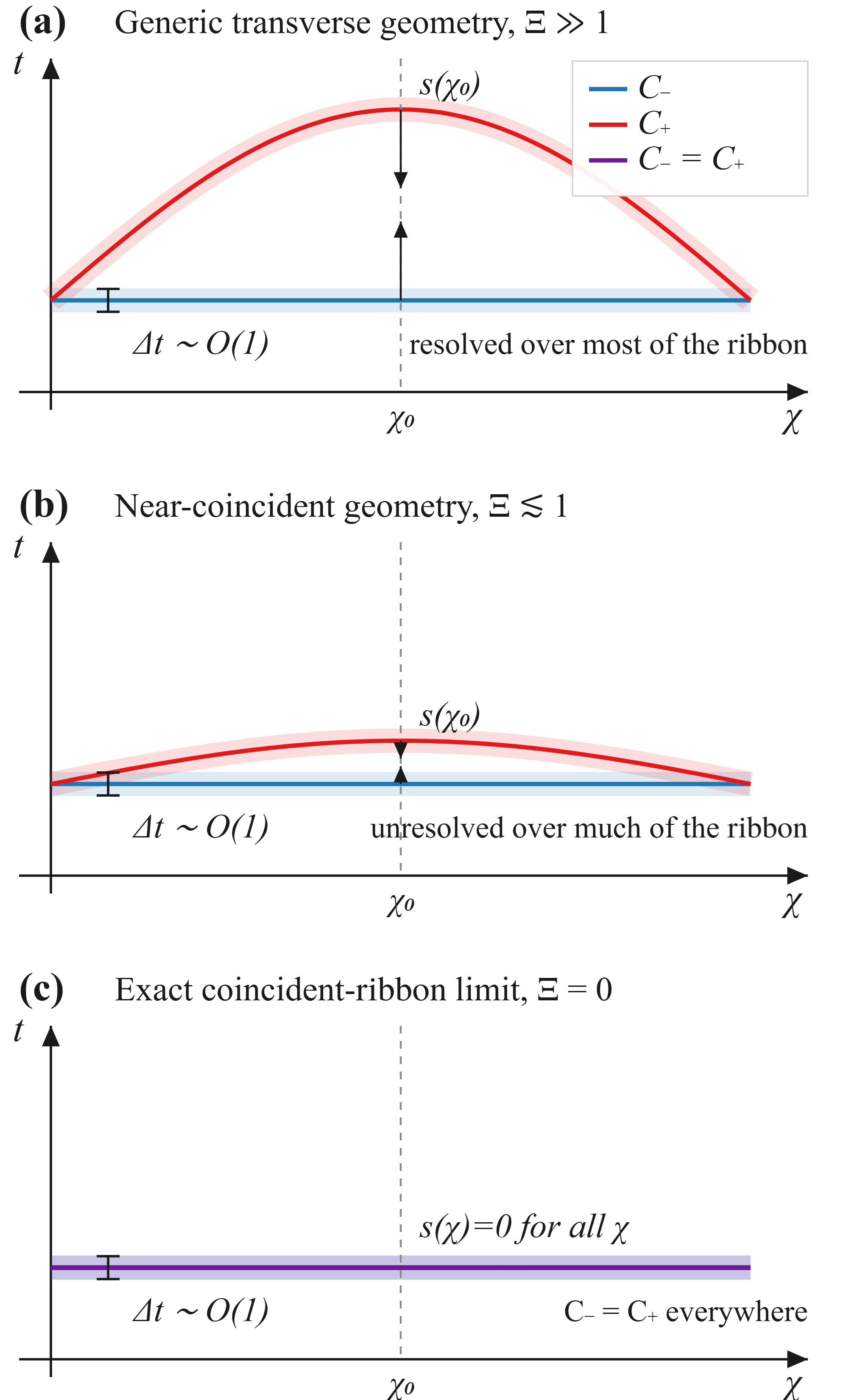}
\caption{Geometry of two mover ribbons approaching the coincident-ribbon limit along $\phi\rightarrow0$. Left: mover centerlines on the Kibble--Turok sphere. Right: the corresponding ribbons in the longitudinal coordinate, $\chi$, and transverse Airy coordinate, $t$. The separation, $s(\chi)$, measures the centerline separation in units of the ribbon width. As $\Xi$ decreases, the centerline separation becomes smaller relative to the ribbon width throughout the great circle. At $\Xi=0$, the ribbons coincide with the same orientation.}
\label{fig:coincidentgeometryscaling}
\end{figure*}

The previous section shows that for $\phi=0,\pi$ the mover ribbons coincide and radiate power as $P_n\propto n^{-1}$. To investigate the transition between the $n^{-1}$ scaling and the generic cusp $n^{-4/3}$ scaling we introduce a longitudinal angular coordinate $\chi$ which tracks the mover on the Kibble--Turok sphere shown in Fig.~\ref{fig:coincidentgeometryscaling}. 

At each position $\chi$ along $C_-$, the two mover centerlines have an angular separation, $d(\chi)$, and each mover ribbon has a finite transverse width $\Delta\theta\sim n^{-1/3}$. As $\phi$ approaches either endpoint, $d(\chi) \rightarrow 0$, and the two mover ribbons overlap. The level of overlap depends on how $d(\chi)$ compares with the ribbon width $\Delta\theta$.

The angular distance between the center of the two mover ribbons is determined through, 
\begin{equation}\label{eq:bandseparation}
d(\chi)=\sin^{-1}|\sin\chi\,\sin\phi|,
\end{equation}
where $\chi$ parametrizes position along  $C_-$ and the intersections occur at $\chi=0,\pi$. Consider a small region at an endpoint such the separation becomes small. So, Eq.~\eqref{eq:bandseparation} becomes
\begin{equation}
d(\chi)\simeq|\sin\chi\,\sin\phi|.
\end{equation}

We saw in the previous section that the angular ribbon width scales as $\Delta\theta\sim n^{-1/3}$. The separation of the two centerlines in units of this width is therefore
\begin{equation}
\frac{d(\chi)}{\Delta\theta}
\sim n^{1/3}d(\chi).
\end{equation}
Therefore, for small separations we have, 
\begin{equation}
\begin{aligned}
n^{1/3}d(\chi)
&\simeq n^{1/3}|\sin\chi\,\sin\phi| \\
&=\Xi|\sin\chi|,
\end{aligned}
\label{eq:scaledseparation}
\end{equation}
where $\Xi\equiv n^{1/3}|\sin\phi|$ measures the characteristic centerline separation in units of the single-mover ribbon width. For $\Xi\ll1$, the separation remains smaller than the ribbon width over the full great circle and the two ribbons are unresolved. For $\Xi\gg1$, the ribbons are resolved except in narrow neighborhoods around $\chi=0,\pi$, where the centerlines cross, which is the case for generic cusps.

The relation between the transverse Airy coordinates, $t_-$ and $t_+$, depends on the relative mover orientation. The normals of the two mover planes satisfy
\begin{equation}
\hat{\mathbf n}_-\cdot\hat{\mathbf n}_+=\cos\phi.
\end{equation}
In the narrow Airy region, a transverse displacement, $t=t_-$, relative to $C_-$ projects onto the transverse coordinate of $C_+$ as
\begin{equation}
t_+=t\cos\phi\,+s(\chi),
\qquad
s(\chi)=\Xi\sin\chi,
\label{eq:tshift}
\end{equation}
where $s(\chi)$ is the signed centerline separation whose magnitude reproduces Eq.~\eqref{eq:scaledseparation}.

For the branch approaching $\phi=0$, $\cos\phi\rightarrow1$, and therefore $t_+=t+s$. Substituting these arguments into the Burden integrand, Eq.~\eqref{eq:burden}, gives
\begin{equation}
F(t)F(t+s)-4G(t)G(t+s).
\end{equation}
For the branch approaching $\phi=\pi$, $\cos\phi\rightarrow-1$, giving $t_+=-t+s$, and the same Burden integrand becomes
\begin{equation}
F(t)F(-t+s)-4G(t)G(-t+s).
\end{equation}
Using the parity relations in Eq.~\eqref{eq:parity}, this may be written as
\begin{equation}
F(t)F(t-s)+4G(t)G(t-s).
\end{equation}
The total overlap of the two mover ribbons at a fixed position $\chi$ is obtained by integrating these transverse profiles over $t$.

We therefore define the transverse overlap functions
\begin{align}
\rho_F(s)
&\equiv
\int_{-\infty}^{\infty}F(t)F(t+s)\,dt,
\label{eq:rhoF}\\
\rho_G(s)
&\equiv
\int_{-\infty}^{\infty}G(t)G(t+s)\,dt.
\label{eq:rhoG}
\end{align}
These quantities have a simple meaning: $\rho_F$ and $\rho_G$ measure the area of integrated overlap of the two transverse Airy profiles when their centerlines are separated by $s$ ribbon widths. Since both overlap functions are even in $s$, the two endpoint branches are
\begin{equation}
\begin{aligned}
\rho_0(s)&\equiv\rho_F(s)-4\rho_G(s),\\
\rho_\pi(s)&\equiv\rho_F(s)+4\rho_G(s).
\end{aligned}
\label{eq:orientationoverlaps}
\end{equation}
where $\rho_0$ approaches the aligned, $\phi=0$, endpoint and $\rho_\pi$ approaches the anti-aligned, $\phi=\pi$, endpoint. The remaining integral is along the mover great circle and substituting $s=\Xi\sin\chi$ gives two scaling functions
\begin{equation}\label{eq:masterscaling}
\boxed{
\begin{aligned}
nP_n^{(0)}
&\simeq \Phi_0(\Xi)
=16\pi\int_0^\pi d\chi\,
\rho_0(\Xi\sin\chi),\\
nP_n^{(\pi)}
&\simeq \Phi_\pi(\Xi)
=16\pi\int_0^\pi d\chi\,
\rho_\pi(\Xi\sin\chi).
\end{aligned}}
\end{equation}
where $\Xi=n^{1/3}|\sin\phi|$, and $P_n^{(0)}$ and $P_n^{(\pi)}$ denote the two aligned and anti-aligned orientations, respectively.

The scaling variable, $\Xi=n^{1/3}|\sin\phi|$ is composed of the harmonic number, $n$, and the loop angle, $\phi$. Different combinations of $n$ and $\phi$ can have the same $\Xi$, and the same separation, $|s(\chi)|=\Xi|\sin\chi|$. The functions, $\Phi_0(\Xi)$ and $\Phi_\pi(\Xi)$ describe configurations approaching the $\phi=0$ and $\phi=\pi$ endpoints, respectively.

It is easy to check that the $\Xi\rightarrow0$ limit reproduces the Coincident-Ribbon Limit derived in the previous section. In this case $s\rightarrow0$ everywhere along the great circle, so
\begin{align}
\rho_F(0)&=\int_{-\infty}^{\infty}F^2(t)\,dt,\\
\rho_G(0)&=\int_{-\infty}^{\infty}G^2(t)\,dt.
\end{align}
At zero separation, the two endpoint overlap functions therefore reduce to
\begin{equation}
\begin{aligned}
\rho_0(0)&=\rho_F(0)-4\rho_G(0)=A_0,\\
\rho_\pi(0)&=\rho_F(0)+4\rho_G(0)=A_\pi.
\end{aligned}
\end{equation}
Equation~\eqref{eq:masterscaling} then gives
\begin{equation}
\Phi_0(0)=16\pi^2 A_0,
\qquad
\Phi_\pi(0)=16\pi^2 A_\pi.
\end{equation}
and therefore
\begin{equation}\label{eq:smallXi}
P_n\longrightarrow
\begin{cases}
\Phi_0(0)n^{-1}, & \phi\rightarrow0,\\
\Phi_{\pi}(0) n^{-1}, & \phi\rightarrow\pi.
\end{cases}
\end{equation}
These are exactly the two Coincident-Ribbon endpoint results derived in Eqs.~\eqref{eq:Iminus} and~\eqref{eq:Iplus}. 

Similarly, for $\Xi\gg1$, the centerlines are separated by more than the ribbon width $\Delta t$ over most of the KT sphere, meaning their Airy profiles don't overlap significantly except near the two intersections. At this separation, the generic cusp scaling of $n^{-4/3}$ is recovered. 

For $\Xi\gg1$, the significant overlap happens only near the two intersections at $\chi=0$ and $\chi=\pi$, which is the case for a generic cusp. Expanding near $\chi=0$ gives
\begin{equation}
\sin\chi\simeq\chi,
\qquad
s\simeq\Xi\chi.
\end{equation}
Likewise, near $\chi=\pi$, defining $\delta\chi=\pi-\chi$ gives
\begin{equation}
\sin\chi\simeq\delta\chi,
\qquad
s\simeq\Xi\delta\chi.
\end{equation}
We consider ``significant overlap" to mean $|s|\lesssim O(1)$, so the longitudinal extent of each of the two emitting regions scales as
\begin{equation}
\Delta\chi\sim\Xi^{-1}.
\end{equation}

At large harmonic numbers, the scaling functions describe how the power spectrum transitions from the $n^{-1}$ coincident-ribbon regime to the $n^{-4/3}$ resolved-cusp regime as the mover ribbons separate. Their common large-$\Xi$ limit also recovers the generic cusp spectrum at any fixed $0<\phi<\pi$. Near either cusp intersection, $\sin\chi\simeq\chi$ and $t_+=t\cos\phi+\Xi\chi$. Changing variables to $y=t\cos\phi+\Xi\chi$ gives $d\chi=dy/\Xi$. The angular integral then separates into two identical integrals of $F$, leaving an overall factor of $1/\Xi$. The interference contribution vanishes at this order because $G$ is odd and its integral over the real line is zero. Including both cusp intersections and using Burden's normalization gives
\begin{equation}\label{eq:genericCuspCoefficient}
P_n\sim\frac{16\pi}{n^{4/3}|\sin\phi|}
\left[\int_{-\infty}^{\infty}F(t)\,dt\right]^2
\simeq\frac{13.4686}{n^{4/3}|\sin\phi|}.
\end{equation}
Numerically, $\int_{-\infty}^{\infty}F(t)\,dt=0.5176388076$, giving $16\pi[\int F]^2=13.46863276$. The factor $1/|\sin\phi|$ reflects the overlap area of two narrow mover ribbons crossing at angle $\phi$: smaller crossing angles produce a larger emitting region. The complete crossover functions, however, are derived near the endpoints and are not exact expressions for arbitrary finite $n$ and $\phi$.

\begin{figure}[!t]
  \centering
  \includegraphics[width=\columnwidth]{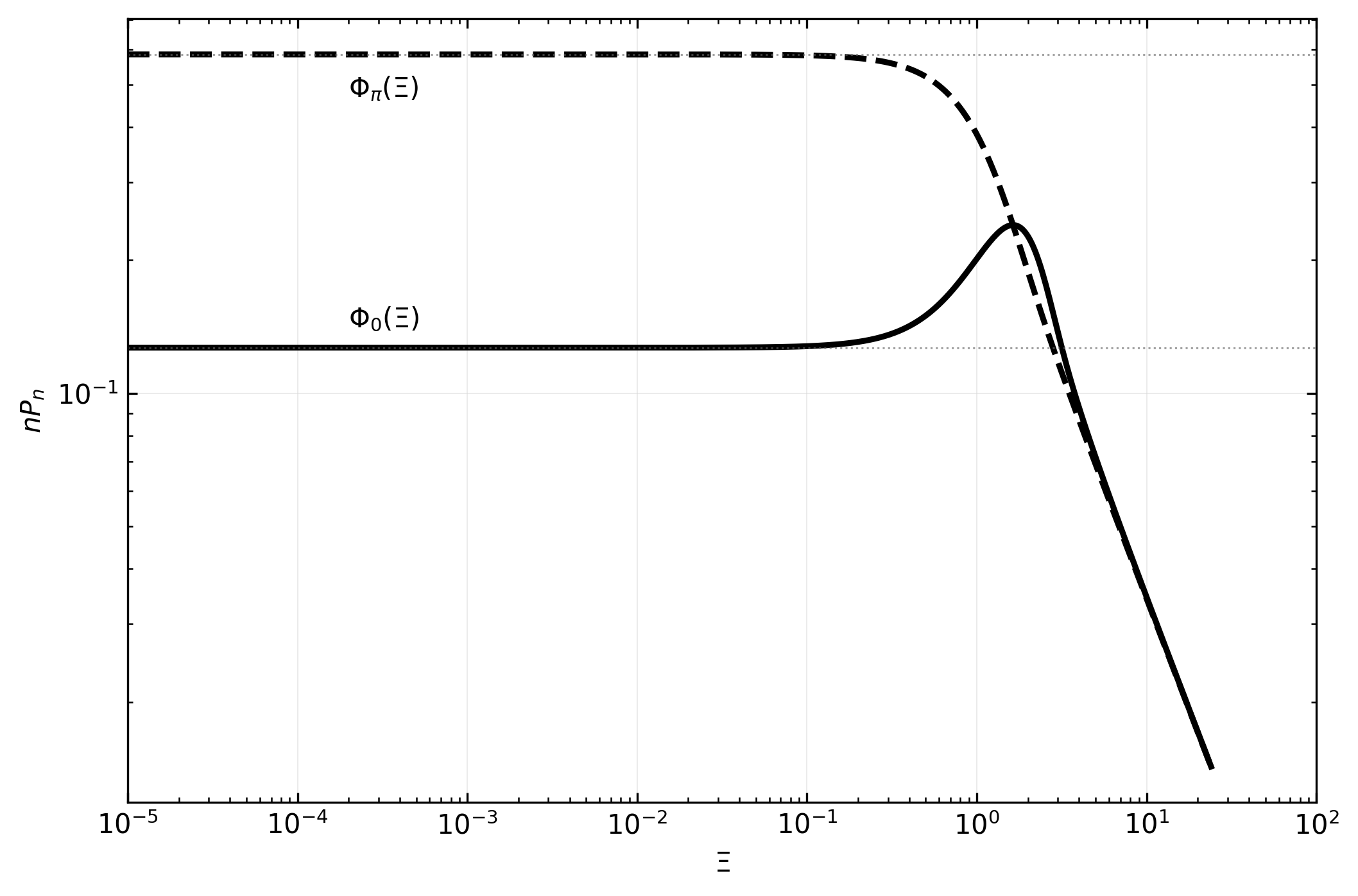}
    \caption{Plot of $nP_n$ versus $\Xi$, showing the universal scaling functions $\Phi_0(\Xi)$ and $\Phi_\pi(\Xi)$. The two branches approach their respective Coincident-Ribbon limits as $\Xi\rightarrow0$, cross over at $\Xi\sim O(1)$, and converge to the common $\Phi(\Xi)\propto\Xi^{-1}$ behavior for $\Xi\gg1$.}
  \label{fig:nPnvsXianalytic}
\end{figure}
We consider the crossover to begin when the maximum ribbon separation becomes comparable to the ribbon width, or equivalently when $\Xi\sim O(1)$.

\subsection{Crossover Harmonic}

The transition between the coincident-ribbon and resolved-cusp regimes occurs when the separation between the mover centerlines becomes comparable to their angular width. In terms of the scaling variable $\Xi=n^{1/3}|\sin\phi|$, this corresponds to $\Xi\sim O(1)$. We define the characteristic crossover harmonic, $n_c$, as the harmonic at which this condition is satisfied. Setting $n_c^{1/3}|\sin\phi|\sim1$ gives
\begin{equation}\label{eq:ncscaling}
n_c\propto|\sin\phi|^{-3}.
\end{equation}
Thus, the closer $\phi$ lies to either endpoint, the larger the harmonic number required to resolve the two mover ribbons. For any fixed $0<\phi<\pi$, increasing $n$ eventually gives $\Xi\gg1$, and the spectrum approaches the canonical $P_n\propto n^{-4/3}$ scaling. At the exact endpoints, however, $\sin\phi=0$ and therefore $\Xi=0$ for \emph{every} harmonic; the ribbons remain coincident, and the $P_n\propto n^{-1}$ scaling persists to arbitrarily large $n$.

We check the calculation for the scaling of $n_c$ numerically.  We define $n_c$ on the $\phi\rightarrow0$ branch using the midpoint of effective slope of the two regimes, $q_{\rm eff}=\frac{7}{6}$; we chose this value as a numerical criterion to define the crossover as this value is the midpoint between the coincident-ribbon exponent, \(q_{\mathrm{eff}}=1\), and the generic cusp exponent, \(q_{\mathrm{eff}}=4/3\). Because the effective slope is not monotonic, the crossover is identified using the crossing associated with the eventual approach to the generic cusp regime. Fitting our results for the crossover harmonics gives
\begin{equation}
n_c^{\rm num}\propto|\sin\phi|^{-3.068\pm0.020}.
\end{equation}

The fitted exponent differs from the predicted asymptotic value of $-3$ by approximately $2.3\%$. The quoted uncertainty is the uncertainty of the numerical fit and does not account for systematic corrections associated with finite harmonic number, finite angular separation, or the operational definition of the crossover. The deviation may therefore reflect departures from the leading-order asymptotic regime rather than a modification of the inverse-cubic scaling law. The scaling collapse in Fig.~\ref{fig:nPnvsXinumerics} provides a more direct test of the predicted dependence on $\Xi=n^{1/3}|\sin\phi|$.

This calculation for the crossover regime is consistent with the  behavior found by Vachaspati and Vilenkin through a different approach. Using the Bessel-function representation of the $\alpha=0$ trajectories, they found that the canonical $n^{-4/3}$ scaling is reached only for harmonics satisfying $n\gg|\sin\phi|^{-3}$ \cite{Vachaspati1985}. This is equivalent to the condition $\Xi=n^{1/3}|\sin\phi|\gg1$ derived here, and for $\Xi\sim O(1)$ we achieve the same crossover scaling, $n_c\propto|\sin\phi|^{-3}$. This formulation gives this condition a geometric interpretation: the crossover occurs based on the angular separation of the two mover ribbons and their harmonic-dependent Airy width.

Additionally, Damour and Vilenkin derived the generic cusp beam width, $\Delta\theta\sim n^{-1/3}$, from a local expansion about an isolated cusp \cite{Damour2001}. Their treatment therefore supplies the single-mover angular scale underlying our construction, but assumes the usual localized cusp geometry and does not track the relative separation of the two mover ribbons as they approach coincidence. The coincident-ribbon regime and the scaling variable, $\Xi$, extend this picture by comparing that same $n^{-1/3}$ width directly with the separation of the two ribbons, connecting the unresolved $P_n\propto n^{-1}$ endpoint regime continuously to the resolved $P_n\propto n^{-4/3}$ cusp regime. 

\begin{figure}[!htbp]
\centering
\includegraphics[width=\columnwidth]{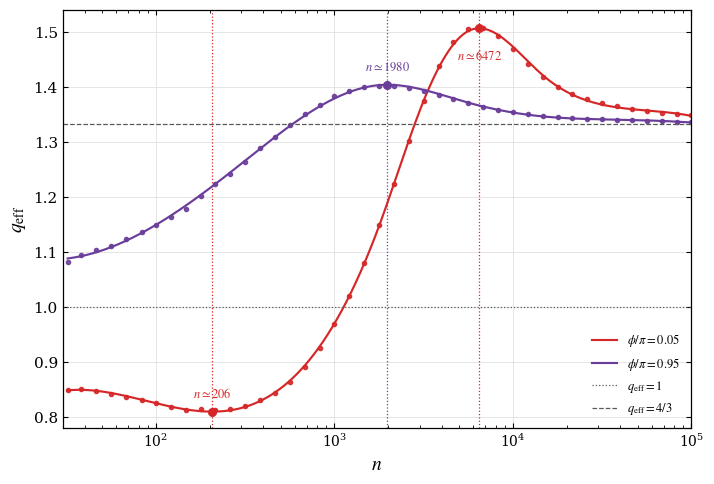}
\caption{Effective slope $q_{\rm eff}=-d\ln P_n/d\ln n$, for $\phi/\pi=0.05$ (red) and $0.95$ (violet). The horizontal lines mark the coincident-ribbon value, $q_{\rm eff}=1$, and the generic cusp value, $q_{\rm eff}=4/3$. Vertical dotted lines mark the extrema from the second-derivative test. Although the two configurations have the same $|\sin\phi|$ and therefore the same $\Xi(n)$, their different mover orientations produce distinct crossover behavior before both approach $q_{\rm eff}=4/3$ at large $n$.}
\label{fig:qeff2}
\end{figure}

The structure of Fig.~\ref{fig:qeff2} explains the changes in slope we observed in $P_n$ vs. $n$ in Fig.~\ref{fig:spectra}, which starts at but is not localized to $n_c$. Near the $\phi=0$ endpoint, the coincident ribbons interfere destructively. As the ribbons begin to separate, this destructive interference is reduced, causing $q_{\rm eff}$ to fall below unity and $P_n$ to temporarily decrease more slowly than $n^{-1}$. As the ribbons resolve further, the loss of geometric overlap becomes relevant and $q_{\rm eff}$ rises above $4/3$ before relaxing back toward $4/3$. Near $\phi=\pi$, the coincident ribbons instead interfere constructively, so their separation removes this enhancement and $q_{\rm eff}$ rises immediately. The different curvature seen in $P_n$ is therefore not a change in the underlying asymptotic cusp exponent, but the finite crossover produced by the orientation-dependent interference of the two mover ribbons.

\subsection{Radiation Efficiency}

The scaling law also describes the behavior of the total radiative
efficiency, $\gamma$, from Eq.~\eqref{eq:gamma} near the two degenerate endpoints.

In the high-harmonic regime, the sum may be approximated by
\begin{equation}
\gamma_{\rm high}(\phi)
\simeq
\int_{n_0}^{\infty}\frac{dn}{n}\,
\Phi_{0,\pi}\left(n^{1/3}|\sin\phi|\right),
\qquad n_0\gg1.
\end{equation}
Changing variables from $n$ to $\Xi=n^{1/3}|\sin\phi|$ gives
\begin{equation}
\frac{dn}{n}=3\frac{d\Xi}{\Xi},
\end{equation}
and therefore
\begin{equation}
\gamma_{\rm high}
\simeq
3\int_{\Xi_0}^{\infty}\frac{d\Xi}{\Xi}\,
\Phi_{0,\pi}(\Xi),
\qquad
\Xi_0=n_0^{1/3}|\sin\phi|.
\label{eq:gammaScaling}
\end{equation}

As either endpoint is approached, $\Xi_0\rightarrow0$. In the small-$\Xi$ region, $\Phi_{0,\pi}(\Xi)\simeq\Phi_{0,\pi}(0)$. To isolate the logarithmic contribution, we divide the integral at a fixed value $\Xi_*\ll1$, chosen independently of $\phi$. This separates the region where the scaling function approaches its endpoint value from the remaining finite contribution:
\begin{equation}
\begin{gathered}
\gamma_{\rm high}
\simeq
3\int_{\Xi_0}^{\Xi_*}\frac{d\Xi}{\Xi}\,
\Phi_{0,\pi}(\Xi)
+
3\int_{\Xi_*}^{\infty}\frac{d\Xi}{\Xi}\,
\Phi_{0,\pi}(\Xi)
\\[6pt]
\sim
3\Phi_{0,\pi}(0)
\int_{\Xi_0}^{\Xi_*}\frac{d\Xi}{\Xi}
\\[6pt]
=
3\Phi_{0,\pi}(0)
\ln\frac{\Xi_*}{\Xi_0}.
\end{gathered}
\label{eq:gammaEndpointIntegral}
\end{equation}
The second integral remains finite as $\Xi_0\rightarrow0$ and therefore
does not contribute to the leading endpoint growth.

\begin{figure}[!htbp]
\centering
\includegraphics[width=\columnwidth]{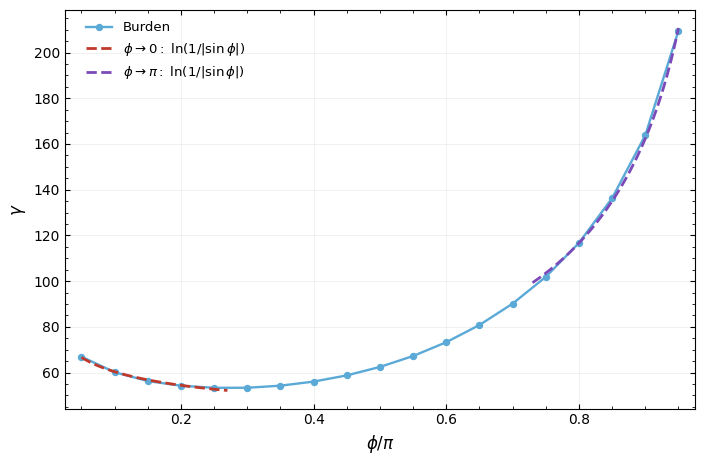}
\caption{Radiative efficiency $\gamma$ as a function of $\phi$. The logarithmic endpoint behavior predicted by Eq.~\eqref{eq:gammaEndpoint} is compared with the numerical results obtained from Burden's exact expression, Eq.~\eqref{eq:burden}.}
\label{fig:gammavphiendpoint}
\end{figure}

Since $\Xi_0=n_0^{1/3}|\sin\phi|$, the factors $\Xi_*$ and $n_0$ contribute only finite constants. Using Burden's normalization, the leading endpoint behavior of the full radiative efficiency is therefore
\begin{equation}\label{eq:gammaEndpoint}
\gamma(\phi)\sim
\begin{cases}
15.0129\,\ln\!\left(1/|\sin\phi|\right), & \phi\to0,\\
69.2363\,\ln\!\left(1/|\sin\phi|\right), & \phi\to\pi.
\end{cases}
\end{equation}
The logarithmic coefficients are determined by the coincident-ribbon endpoint amplitudes. Contributions from low harmonics and the crossover region remain finite as either endpoint is approached and do not affect the leading divergence. The numerical results from Burden's calculation support this endpoint behavior as shown in Fig.~\ref{fig:gammavphiendpoint}.

This behavior has a simple interpretation: for small, but
nonzero $|\sin\phi|$, the $P_n\propto n^{-1}$ regime persists until
$n_c\sim|\sin\phi|^{-3}$, after which the spectrum crosses over to the
summable $n^{-4/3}$ cusp tail. Approaching an endpoint therefore
extends the $n^{-1}$ region over an increasing range of harmonics,
producing the logarithmic growth in Eq.~\eqref{eq:gammaEndpoint}.

\begin{figure}[!t]
  \centering
  \includegraphics[width=\columnwidth]{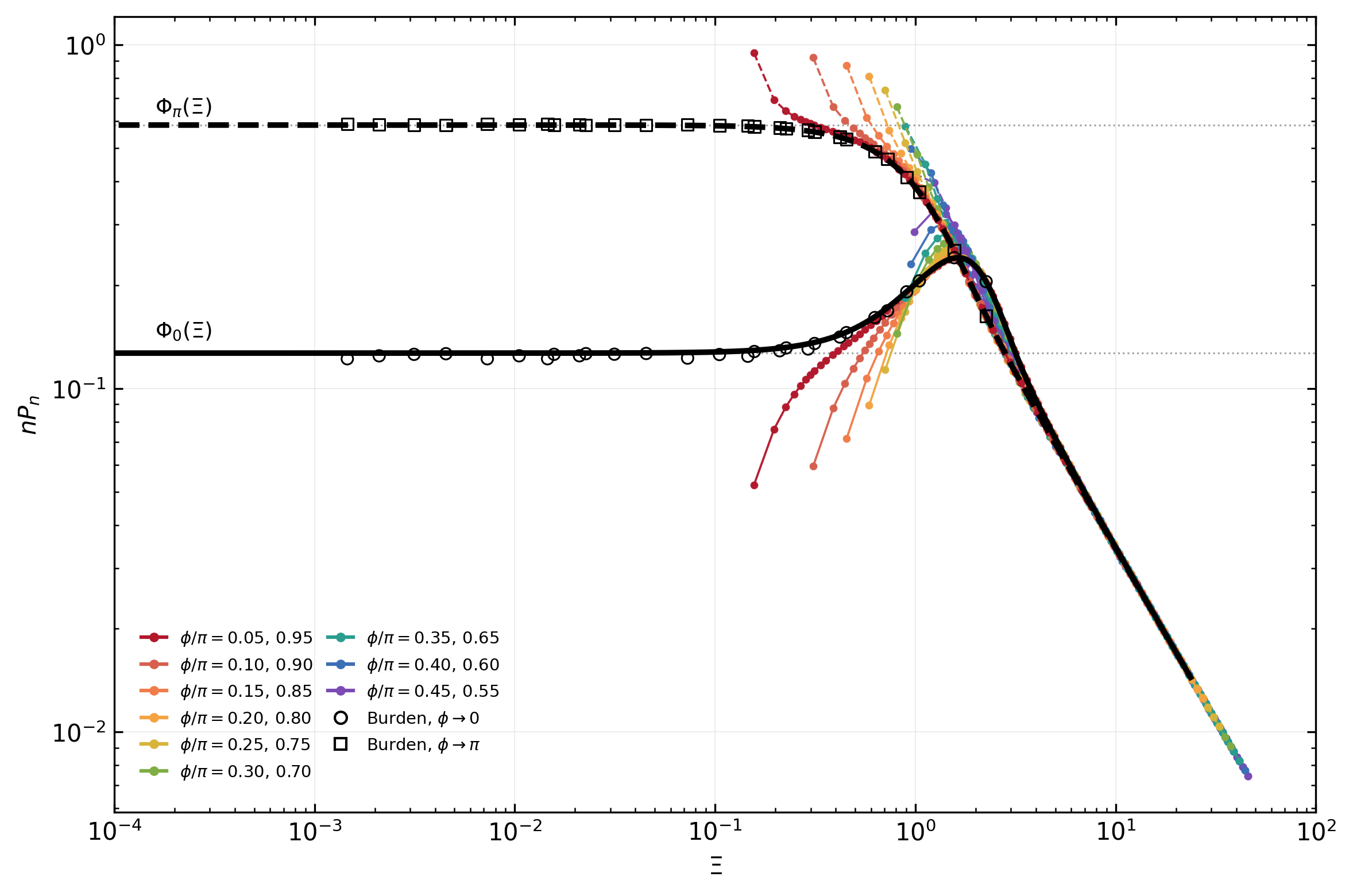}
    \caption{Same plot as Fig.~\ref{fig:nPnvsXianalytic}, with numerical data from Burden's exact formula and our \texttt{colv2} integrator overlaid. The numerical results collapse onto the predicted scaling functions $\Phi_0(\Xi)$ and $\Phi_\pi(\Xi)$, reproducing both the endpoint behavior and the crossover to the common large-$\Xi$ regime.}
  \label{fig:nPnvsXinumerics}
\end{figure}

At the exact endpoints, the situation is different. Since $\Xi=0$ for
every harmonic, the crossover never occurs and $P_n\propto n^{-1}$
persists throughout the high-harmonic spectrum. The corresponding
harmonic sum for $\gamma$ is therefore logarithmically divergent in
the ideal Nambu--Goto limit. For every fixed $0<\phi<\pi$, however,
the crossover to $P_n\propto n^{-4/3}$ renders the high-harmonic
contribution convergent. Together, these results connect the coincident-ribbon and resolved-cusp regimes through a single geometric crossover controlled by $\Xi$. We test the scaling law directly by plotting the calculated power against the scaling variable, $\Xi$. Figure~\ref{fig:nPnvsXinumerics} tests the collapse of $nP_n$ onto the two functions, $\Phi_0(\Xi)$ and $\Phi_\pi(\Xi)$.

\begin{figure}[!t]
  \centering
  \includegraphics[width=\columnwidth]{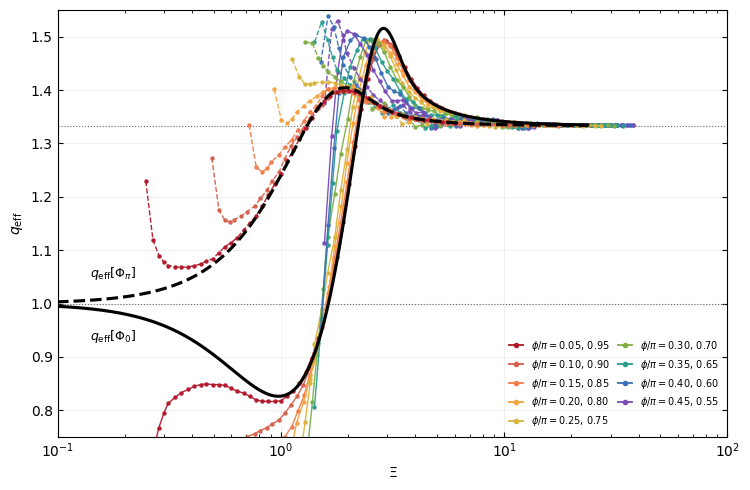}
    \caption{Effective slope, $q_{\rm eff}= -d\ln P_n/d\ln n$ vs. $\Xi$. Colored curves represent different $\phi$ values, and the black curves represent the effective slope of the two scaling functions. The difference in mover orientations (aligned vs anti-aligned) leads to the differing initial behavior around $q_{\rm eff} \sim 1 \rightarrow n^{-1}$ before both curves collapsing onto the $q_{\rm eff} \sim 1.33 \rightarrow n^{-4/3}$ scaling.}
  \label{fig:nPnqeff}
\end{figure}

The scaling law provides a description of $P_n$ at the two Coincident-Ribbon endpoints and into the generic cusp regime through the variable $\Xi=n^{1/3}|\sin\phi|$. Near $\phi=0$ and $\phi=\pi$, the harmonic power is described by $P_n=n^{-1}\Phi_0(\Xi)$ and $P_n=n^{-1}\Phi_\pi(\Xi)$, respectively. They reproduce the $P_n\propto n^{-1}$ coincident-ribbon regime for $\Xi\ll1$, including the exact endpoint limits at $\Xi=0$, describe the orientation-dependent physics as the ribbons separate, and approach the generic $P_n\propto n^{-4/3}$ cusp behavior for $\Xi\gg1$. This treatment also gives the characteristic crossover scaling, $n_c\propto|\sin\phi|^{-3}$, and the logarithmic growth of $\gamma$ as either endpoint is approached.

The numerical calculations support this understanding. The calculated $nP_n$ values near both endpoints collapse onto the corresponding scaling functions when plotted against $\Xi$, while the effective slopes reproduce the distinct orientation-dependent crossover behavior and approach $q_{\rm eff}=4/3$ at large $\Xi$.

\FloatBarrier
\section{Discussion}
\label{sec:discussion}

The distinction between the generic $n^{-4/3}$ cusp spectrum and the $n^{-1}$ coincident-ribbon regime is geometric. For a generic cusp, the two mover ribbons intersect transversely, so their common angular support shrinks in two directions, $\Delta\Omega\sim n^{-2/3}$. At the coincident-ribbon endpoints, the overlap remains extended over an $O(1)$ longitudinal extent and shrinks only transversely, giving $\Delta\Omega\sim n^{-1/3}$. The local Airy scaling is unchanged; the different power laws arise from the different angular measure of the emitting region. The scaling variable $\Xi=n^{1/3}|\sin\phi|$ and the functions $\Phi_0$ and $\Phi_\pi$ connect these two limits.

Recent work by Suresh and Chernoff \cite{Suresh2024} provides a related stationary-phase picture in which the left- and right-moving contributions are treated separately. They show that at finite harmonics, significant radiation can arise not only at exact cusp intersections but also when the two tangent curves pass near one another. As the harmonic number increases, the ribbon widths decrease and the contributions from tangent curves with fixed nonzero separation diminish. The exact coincident-ribbon limit describes the zero-separation case, $\Xi\rightarrow0$, which was not investigated by \cite{Suresh2024}.

The $n^{-1}$ scaling also modifies the behavior of the total gravitational radiation efficiency, $\gamma=\sum_n P_n$. For every fixed $0<\phi<\pi$, the spectrum eventually approaches $n^{-4/3}$ and the total power is finite. As either endpoint is approached, the crossover harmonic scales as $n_c\sim|\sin\phi|^{-3}$, extending the $n^{-1}$ regime over progressively more harmonics. This produces logarithmic growth, $\gamma\sim\ln(1/|\sin\phi|)$. At the exact endpoints, the $n^{-1}$ behavior persists to arbitrarily high harmonics and the harmonic sum is logarithmically divergent in the ideal Nambu--Goto limit.

\section{Conclusion}
\label{sec:conclusion}

The results presented here provide a framework for understanding gravitational radiation from cosmic string cusps. The mover-ribbon description provides an explanation for the delineation of the generic $n^{-4/3}$ and the coincident $n^{-1}$ scalings. This distinction may be important for finite-frequency observations which can sample the crossover rather than the asymptotic $n^{-4/3}$ regime.

A natural next step is to extend this construction beyond the $\alpha=0$ Vachaspati--Vilenkin family. For $\alpha\neq0$, the mover curves are no longer restricted to the simple great-circle geometry considered in this paper, and the  intersections, relative orientations, and local separations vary around the Kibble--Turok sphere. The parameter $\alpha$ can be considered as a mover arc curvature parameter, and one mover arc develops loops along its trajectory with differing acuity as $\alpha \rightarrow 1$. Moreover, $\alpha \neq 0$ loops contain up to 6 cusps, and could potentially have more cusp-cusp interference than just the 2 cusp case here. Applying the finite-width mover-ribbon picture to these configurations will test whether the overlap-controlled scaling found here is specific to the degenerate $\alpha=0$ endpoints or represents a more general feature of cusp radiation.

More generally, the mover-ribbon picture opens up a wider class of radiation geometries in which several stationary or nearly stationary regions can contribute at once. Their finite-width beams can overlap, separate, and interfere in ways that are lost when each cusp is treated as an isolated asymptotic event. Extending this picture to more general loops will show whether these geometries leave recognizable structure in the gravitational-wave spectrum and, ultimately, whether these finite-frequency features survive integration over a cosmological loop population to produce distinguishable structure in the stochastic gravitational-wave background. At the same time, the logarithmic divergence found at the Coincident-Ribbon endpoints provides a particularly simple setting for investigating how finite string width, gravitational backreaction, or other short-distance physics ultimately regulates the high-harmonic Nambu--Goto spectrum. These questions provide a path from the idealized geometries studied here toward understanding the radiation produced by realistic cosmic string loops and networks.

\nocite{PRDTitleControl}
\bibliographystyle{apsrev4-2}
\bibliography{CatastropheTheoryPaperReferences}

@CONTROL{PRDTitleControl,
    title = "0"
}

@article{Arnold1975,
  title = {{{CRITICAL POINTS OF SMOOTH FUNCTIONS AND THEIR NORMAL FORMS}}},
  author = {Arnol'd, Vladimir I.},
  year = {1975},
  journal = {Russ. Math. Surv.},
  volume = {30},
  number = {5},
  pages = {1},
  doi = {10.1070/RM1975v030n05ABEH001521},
  url = {https://iopscience.iop.org/article/10.1070/RM1975v030n05ABEH001521},
}

@article{Auclair2019,
  title = {Cosmic String Loop Production Functions},
  author = {Auclair, Pierre and Ringeval, Christophe and Sakellariadou, Mairi and Steer, Daniele},
  year = {2019},
  journal = {J. Cosmol. Astropart. Phys.},
  volume = {2019},
  number = {06},
  eprint = {1903.06685},
  archivePrefix = {arXiv},
  primaryClass = {astro-ph},
  pages = {015},
  doi = {10.1088/1475-7516/2019/06/015},
  url = {http://arxiv.org/abs/1903.06685},
}

@article{Auclair2023,
  title = {Cosmic String Bursts in {{LISA}}},
  author = {Auclair, Pierre and Babak, Stanislav and Leclere, Hippolyte Quelquejay and Steer, Danièle A.},
  year = {2023},
  journal = {Phys. Rev. D},
  volume = {108},
  number = {4},
  eprint = {2305.11653},
  archivePrefix = {arXiv},
  primaryClass = {gr-qc},
  pages = {043519},
  doi = {10.1103/PhysRevD.108.043519},
  url = {http://arxiv.org/abs/2305.11653},
}

@misc{Auclair2026,
  author        = {Auclair, Pierre and Gharib, Chams and Steer, Dani{\`e}le},
  title         = {Diamonds in the Sky: The Shape of Gravitational Waves from Cosmic String Cusps},
  year          = {2026},
  eprint        = {2610.39983},
  archivePrefix = {arXiv},
  primaryClass  = {gr-qc},
  url           = {https://arxiv.org/abs/2610.39983}
}

@incollection{Berry1980,
  title = {{{IV Catastrophe Optics}}: {{Morphologies}} of {{Caustics}} and {{Their Diffraction Patterns}}},
  shorttitle = {{{IV Catastrophe Optics}}},
  booktitle = {Progress in {{Optics}}},
  author = {Berry, M.V. and Upstill, C.},
  year = {1980},
  volume = {18},
  pages = {257--346},
  doi = {10.1016/S0079-6638(08)70215-4},
  url = {https://linkinghub.elsevier.com/retrieve/pii/S0079663808702154},
  isbn = {978-0-444-85445-2},
}

@article{Berry2015,
  title = {Nature’s Optics and Our Understanding of Light},
  author = {Berry, M.V.},
  year = {2015},
  journal = {Contemp. Phys.},
  volume = {56},
  number = {1},
  pages = {2--16},
  doi = {10.1080/00107514.2015.971625},
  url = {https://www.tandfonline.com/doi/full/10.1080/00107514.2015.971625},
}

@article{Blanco-Pillado2014a,
  title = {The Number of Cosmic String Loops},
  author = {Blanco-Pillado, Jose J. and Olum, Ken D. and Shlaer, Benjamin},
  year = {2014},
  journal = {Phys. Rev. D},
  volume = {89},
  number = {2},
  eprint = {1309.6637},
  archivePrefix = {arXiv},
  primaryClass = {astro-ph},
  pages = {023512},
  doi = {10.1103/PhysRevD.89.023512},
  url = {http://arxiv.org/abs/1309.6637},
}

@article{Burden1985,
  title = {Gravitational Radiation from a Particular Class of Cosmic Strings},
  author = {Burden, C. J.},
  year = {1985},
  journal = {Phys. Lett. B},
  volume = {164},
  number = {4},
  pages = {277--281},
  doi = {10.1016/0370-2693(85)90326-0},
  url = {https://www.sciencedirect.com/science/article/pii/0370269385903260},
}

@article{Chester1957,
  title = {An Extension of the Method of Steepest Descents},
  author = {Chester, C. and Friedman, B. and Ursell, F.},
  year = {1957},
  journal = {Math. Proc. Cambridge Philos. Soc.},
  volume = {53},
  number = {3},
  pages = {599--611},
  doi = {10.1017/S0305004100032655},
  url = {https://www.cambridge.org/core/product/identifier/S0305004100032655/type/journal_article},
}

@article{Connor1984,
  title = {The Uniform Asymptotic Swallowtail Approximation: Practical Methods for Oscillating Integrals with Four Coalescing Saddle Points},
  shorttitle = {The Uniform Asymptotic Swallowtail Approximation},
  author = {Connor, J. N. L. and Curtis, P. R. and Farrelly, D.},
  year = {1984},
  journal = {J. Phys. A: Math. Gen.},
  volume = {17},
  number = {2},
  pages = {283},
  doi = {10.1088/0305-4470/17/2/016},
  url = {https://doi.org/10.1088/0305-4470/17/2/016},
}

@article{Damour2000,
  title = {Gravitational Wave Bursts from Cosmic Strings},
  author = {Damour, Thibault and Vilenkin, Alexander},
  year = {2000},
  journal = {Phys. Rev. Lett.},
  volume = {85},
  number = {18},
  pages = {3761--3764},
  doi = {10.1103/PhysRevLett.85.3761},
  url = {https://link.aps.org/doi/10.1103/PhysRevLett.85.3761},
  eprint = {gr-qc/0004075},
  archivePrefix = {arXiv},
  primaryClass = {gr-qc},
}

@article{Damour2001,
  title = {Gravitational Wave Bursts from Cusps and Kinks on Cosmic Strings},
  author = {Damour, Thibault and Vilenkin, Alexander},
  year = {2001},
  journal = {Phys. Rev. D},
  volume = {64},
  number = {6},
  pages = {064008},
  doi = {10.1103/PhysRevD.64.064008},
  url = {https://link.aps.org/doi/10.1103/PhysRevD.64.064008},
  eprint = {gr-qc/0104026},
  archivePrefix = {arXiv},
  primaryClass = {gr-qc},
}

@article{Farrell2023,
  title = {Logarithmic Catastrophes and {{Stokes}}'s Phenomenon in Waves at Horizons},
  author = {Farrell, L. M. and Howls, C. J. and O'Dell, D. H. J.},
  year = {2023},
  journal = {J. Phys. A: Math. Theor.},
  volume = {56},
  number = {4},
  eprint = {2209.11148},
  archivePrefix = {arXiv},
  primaryClass = {cond-mat.quant-gas},
  pages = {044001},
  doi = {10.1088/1751-8121/acb29e},
  url = {http://arxiv.org/abs/2209.11148},
}

@article{Garfinkle1987,
  title = {Radiation from Kinky, Cuspless Cosmic Loops},
  author = {Garfinkle, David and Vachaspati, Tanmay},
  year = {1987},
  journal = {Phys. Rev. D},
  volume = {36},
  number = {8},
  pages = {2229--2241},
  doi = {10.1103/PhysRevD.36.2229},
  url = {https://link.aps.org/doi/10.1103/PhysRevD.36.2229},
}

@article{Goto1971,
  title = {Relativistic {{Quantum Mechanics}} of {{One-Dimensional Mechanical Continuum}} and {{Subsidiary Condition}} of {{Dual Resonance Model}}},
  author = {Goto, Tetsuo},
  year = {1971},
  journal = {Prog. Theor. Phys.},
  volume = {46},
  number = {5},
  pages = {1560--1569},
  doi = {10.1143/PTP.46.1560},
  url = {https://academic.oup.com/ptp/article-lookup/doi/10.1143/PTP.46.1560},
}

@article{Hindmarsh1995,
  title = {Cosmic Strings},
  author = {Hindmarsh, M. B. and Kibble, T. W. B.},
  year = {1995},
  journal = {Rep. Prog. Phys.},
  volume = {58},
  number = {5},
  eprint = {hep-ph/9411342},
  archivePrefix = {arXiv},
  pages = {477--562},
  doi = {10.1088/0034-4885/58/5/001},
  url = {http://arxiv.org/abs/hep-ph/9411342},
}

@article{Kibble1976c,
  title = {Topology of Cosmic Domains and Strings},
  author = {Kibble, T. W. B.},
  year = {1976},
  journal = {J. Phys. A: Math. Gen.},
  volume = {9},
  number = {8},
  pages = {1387},
  doi = {10.1088/0305-4470/9/8/029},
  url = {https://doi.org/10.1088/0305-4470/9/8/029},
}

@article{Kibble1982,
  title = {Self-Intersection of Cosmic Strings},
  author = {Kibble, T. W. B. and Turok, Neil},
  year = {1982},
  journal = {Phys. Lett. B},
  volume = {116},
  number = {2},
  pages = {141--143},
  doi = {10.1016/0370-2693(82)90993-5},
  url = {https://www.sciencedirect.com/science/article/pii/0370269382909935},
}

@article{Lorenz2010a,
  title = {Cosmic String Loop Distribution on All Length Scales and at Any Redshift},
  author = {Lorenz, Larissa and Ringeval, Christophe and Sakellariadou, Mairi},
  year = {2010},
  journal = {J. Cosmol. Astropart. Phys.},
  volume = {2010},
  number = {10},
  pages = {003},
  doi = {10.1088/1475-7516/2010/10/003},
  url = {https://doi.org/10.1088/1475-7516/2010/10/003},
  eprint = {1006.0931},
  archivePrefix = {arXiv},
  primaryClass = {astro-ph.CO},
}

@unpublished{Nambu1970,
  author = {Nambu, Yoichiro},
  title = {Duality and Hadrodynamics},
  note = {Notes prepared for the Copenhagen High Energy Symposium, August 1970 (unpublished and undelivered)},
  year = {1970},
  url = {https://ncatlab.org/nlab/files/Nambu-DualityAndHadrodynamics.pdf},
}

@book{Olver1974,
  author = {Olver, F. W. J.},
  title = {Asymptotics and Special Functions},
  publisher = {Academic Press},
  address = {New York},
  year = {1974},
  isbn = {978-0-12-525850-0},
}

@misc{Storm2024,
  title = {Gravitational {{Radiation Power Spectrum}} of {{Garfinkle-Vachaspati Cosmic String Loops}}},
  author = {Storm, S. David and Scherrer, Robert J.},
  year = {2024},
  eprint = {2406.06743},
  archivePrefix = {arXiv},
  primaryClass = {gr-qc},
  doi = {10.48550/arXiv.2406.06743},
  url = {http://arxiv.org/abs/2406.06743},
  pubstate = {prepublished},
}

@article{Stott2017,
  title = {Gravitational {{Wave Bursts}} from {{Cosmic String Cusps}} and {{Pseudocusps}}},
  author = {Stott, Matthew J. and Elghozi, Thomas and Sakellariadou, Mairi},
  year = {2017},
  journal = {Phys. Rev. D},
  volume = {96},
  number = {2},
  eprint = {1612.07599},
  archivePrefix = {arXiv},
  primaryClass = {hep-th},
  pages = {023533},
  doi = {10.1103/PhysRevD.96.023533},
  url = {http://arxiv.org/abs/1612.07599},
}

@article{Suresh2024,
  title = {Modeling the {{Beam}} of {{Gravitational Radiation}} from a {{Cosmic String Loop}}},
  author = {Suresh, Namitha and Chernoff, David F.},
  year = {2024},
  journal = {Phys. Rev. D},
  volume = {109},
  number = {12},
  eprint = {2310.00825},
  archivePrefix = {arXiv},
  primaryClass = {astro-ph.CO},
  pages = {123540},
  doi = {10.1103/PhysRevD.109.123540},
  url = {http://arxiv.org/abs/2310.00825},
}

@book{Thom2018,
  title = {Structural {{Stability And Morphogenesis}}},
  author = {Thom, Rene},
  year = {2018},
  series = {Advanced {{Book Program}}},
  edition = {First edition.},
  location = {Boca Raton, FL},
  isbn = {978-0-429-96157-1},
}

@article{Turok1984,
  title = {Grand Unified Strings and Galaxy Formation},
  author = {Turok, Neil},
  year = {1984},
  journal = {Nucl. Phys. B},
  volume = {242},
  number = {2},
  pages = {520--541},
  doi = {10.1016/0550-3213(84)90407-3},
  url = {https://www.sciencedirect.com/science/article/pii/0550321384904073},
}

@article{Vachaspati1985,
  title = {Gravitational Radiation from Cosmic Strings},
  author = {Vachaspati, Tanmay and Vilenkin, Alexander},
  year = {1985},
  journal = {Phys. Rev. D},
  volume = {31},
  number = {12},
  pages = {3052--3058},
  doi = {10.1103/PhysRevD.31.3052},
  url = {https://link.aps.org/doi/10.1103/PhysRevD.31.3052},
}

@article{Vilenkin1982,
  title = {Cosmic {{Strings}} and {{Domain Walls}} in {{Models}} with {{Goldstone}} and {{Pseudo-Goldstone Bosons}}},
  author = {Vilenkin, Alexander and Everett, Allen E.},
  year = {1982},
  journal = {Phys. Rev. Lett.},
  volume = {48},
  number = {26},
  pages = {1867--1870},
  doi = {10.1103/PhysRevLett.48.1867},
  url = {https://link.aps.org/doi/10.1103/PhysRevLett.48.1867},
}

@book{Vilenkin1994,
  title = {Cosmic Strings and Other Topological Defects},
  author = {Vilenkin, A. and Shellard, E. P. S.},
  year = {1994},
  series = {Cambridge Monographs on Mathematical Physics},
  address = {Cambridge},
  isbn = {978-0-521-39153-5},
  pagetotal = {517},
  publisher = {Cambridge University Press},
}

@article{Zeeman1976,
  title = {Catastrophe {{Theory}}},
  author = {Zeeman, E. C.},
  year = {1976},
  journal = {Sci. Am.},
  volume = {234},
  number = {4},
  eprint = {24950329},
  eprinttype = {jstor},
  pages = {65--83},
  url = {https://www.jstor.org/stable/24950329},
}

@book{DLMF,
  editor    = {Olver, Frank W. J. and Lozier, Daniel W. and Boisvert, Ronald F. and Clark, Charles W.},
  title     = {{NIST} Handbook of Mathematical Functions},
  publisher = {Cambridge University Press},
  address   = {New York, NY},
  year      = {2010},
}

@article{NANOGrav2023NewPhysics,
  author    = {{NANOGrav Collaboration}},
  title     = {The {NANOGrav} 15 yr Data Set: Search for Signals from New Physics},
  journal   = {Astrophys. J. Lett.},
  volume    = {951},
  pages     = {L11},
  year      = {2023},
  doi       = {10.3847/2041-8213/acdc91},
  eprint    = {2306.16219},
  archivePrefix = {arXiv},
}

@article{KumeHindmarsh2024,
  author    = {Kume, Jun'ya and Hindmarsh, Mark},
  title     = {Revised Bounds on Local Cosmic Strings from {NANOGrav} Observations},
  journal   = {J. Cosmol. Astropart. Phys.},
  volume    = {2024},
  number    = {12},
  pages     = {001},
  year      = {2024},
  doi       = {10.1088/1475-7516/2024/12/001},
  eprint    = {2404.02705},
  archivePrefix = {arXiv},
}

@article{Wachter2025,
  title = {Numerical Gravitational Backreaction on Cosmic String Loops from Simulations},
  author = {Wachter, Jeremy M. and Olum, Ken D. and {Blanco-Pillado}, Jose J. and Gade, Vishnu R. and Sivakumar, Kirthivarsha},
  year = 2026,
  eprint = {2411.10366},
  primaryclass = {gr-qc},
  archiveprefix = {arXiv},
  journal = {Phys. Rev. D},
  volume = {113},
  pages = {043521},
  doi = {10.1103/16k6-lnyk},
}

@article{Wachter2026,
  title = {More Accurate Gravitational Wave Backgrounds from Cosmic Strings},
  author = {Wachter, Jeremy M. and Olum, Ken D. and {Blanco-Pillado}, Jose J.},
  year = 2026,
  eprint = {2411.16590},
  primaryclass = {gr-qc},
  archiveprefix = {arXiv},
  journal = {Phys. Rev. D},
  volume = {113},
  pages = {083533},
  doi = {10.1103/c6vr-nh41},
}

@article{Wachter2017a,
  title = {Gravitational Backreaction on Piecewise Linear Cosmic String Loops},
  author = {Wachter, Jeremy M. and Olum, Ken D.},
  year = 2017,
  month = jan,
  journal = {Phys. Rev. D},
  volume = {95},
  number = {2},
  pages = {023519},
  publisher = {American Physical Society},
  doi = {10.1103/PhysRevD.95.023519},
  eprint = {1609.01685},
  archivePrefix = {arXiv},
  primaryClass = {gr-qc},
}
\end{document}